\documentclass{ieeeaccess}
\usepackage{cite}
\usepackage{amsmath,amssymb,amsfonts}
\usepackage{algorithmic}
\usepackage{graphicx}
\graphicspath{{img/}}
\usepackage{url}
\usepackage{textcomp}
\usepackage{microtype}
\usepackage{subfigure}
\usepackage{multirow}
\usepackage{hyperref}
\usepackage{pbalance}
\usepackage{bm}
\usepackage{xspace}

\newcommand{\KSoFT}{\mbox{KSoF-T}\xspace}

\makeatletter
\AtBeginDocument{\DeclareMathVersion{bold}
\SetSymbolFont{operators}{bold}{T1}{times}{b}{n}
\SetSymbolFont{NewLetters}{bold}{T1}{times}{b}{it}
\SetMathAlphabet{\mathrm}{bold}{T1}{times}{b}{n}
\SetMathAlphabet{\mathit}{bold}{T1}{times}{b}{it}
\SetMathAlphabet{\mathbf}{bold}{T1}{times}{b}{n}
\SetMathAlphabet{\mathtt}{bold}{OT1}{pcr}{b}{n}
\SetSymbolFont{symbols}{bold}{OMS}{cmsy}{b}{n}
\renewcommand\boldmath{\@nomath\boldmath\mathversion{bold}}}
\makeatother

\def\BibTeX{{\rm B\kern-.05em{\sc i\kern-.025em b}\kern-.08em
    T\kern-.1667em\lower.7ex\hbox{E}\kern-.125emX}}

\begin{document}
\history{Date of publication xxxx 00, 0000, date of current version xxxx 00, 0000.}
\doi{10.1109/ACCESS.20xx.xxxxxxx}

\title{Frame-Level Stuttering Event Detection: A Study of Strong, Weak, Mixed,
and Cross-Lingual Supervision} \author{\uppercase{Petar
Su\v{s}ac}\authorrefmark{1}, \uppercase{Hrvoje D\v{z}apo}\authorrefmark{1}, AND
\uppercase{Sebastian P. Bayerl}\authorrefmark{2}}

\address[1]{University of Zagreb Faculty of Electrical Engineering and Computing, 10000 Zagreb, Croatia}
\address[2]{Rosenheim Technical University of Applied Sciences, 83024 Rosenheim, Germany}

\markboth
{Sušac \headeretal: Frame-Level Stuttering Event Detection: A Study of Strong,
Weak, Mixed, and Cross-Lingual Supervision} {Sušac \headeretal: Frame-Level
Stuttering Event Detection: A Study of Strong, Weak, Mixed, and Cross-Lingual
Supervision}

\corresp{Corresponding author: Petar Sušac (e-mail: petar.susac@fer.unizg.hr).}

\begin{abstract}
Assessing stuttering severity requires knowing when dysfluencies occur and how
long they last, yet most stuttering detection methods classify only speech clips
with limited temporal resolution. We study frame-level stuttering event
detection, which labels short segments of audio to identify the duration of each
dysfluency. The main obstacle is the scarcity of timestamped training data,
which is costly to label by hand. Using two model architectures based on a
fine-tuned Whisper speech encoder, a native frame-level classifier and an
attention-based multiple-instance model, we systematically evaluated four
supervision strategies: fully-supervised training on real and synthetic
timestamped data, weak supervision from clip-level labels, and a combination of
weak and full supervision, across two frame-level datasets (CASA and \KSoFT). We
further study cross-language adaptation from English to German as a low-resource
language case. Fully-supervised training with long input windows performed best
on both CASA and \KSoFT. Speech Efficiency Scores computed from the best models'
output agreed closely with those computed from the reference annotations.
Training on real stuttered speech outperformed far larger amounts of synthetic
rule-based strongly-labeled speech. Mixed-supervision training on weakly- and
strongly-labeled data improved cross-dataset performance under equal-length
input windows. In a cross-language adaptation scenario with unavailable
strongly-labeled target language data, zero-shot transfer with long input
windows was the best overall approach. However, under the equal window length
constraint, weakly-supervised fine-tuning recovered most of the performance gap
on \KSoFT. Together, these findings give practical guidance for building
frame-level stuttering event detection systems under limited, heterogeneous
data.
\end{abstract}


\titlepgskip=-21pt

\maketitle

\section{Introduction}

Stuttering is a speech disorder that affects the fluency of speech. It is
characterized by repetitions, prolongations, and blocks in speech production.
Severe stuttering can have a substantial impact on an individual's communication
abilities and quality of life. Although persistent stuttering in adults is
considered to be incurable, there are various therapeutic approaches conducted
by speech-language pathologists (SLPs) to help individuals manage or reduce
stuttering. A key part of the therapy process is the assessment of stuttering
severity, which helps SLPs to determine the most suitable treatment plan for
each individual and track their progress over time. Quantitative metrics and
assessment protocols have been developed by speech pathology researchers to
assess stuttering severity, such as the percentage of syllables stuttered
(\%SS), Speech Efficiency Score (SES)~\cite{amir_speech_2018}, and the
Stuttering Severity Instrument (SSI)~\cite{riley_stuttering_1972}. These
instruments provide an objective measure of stuttering severity and can be used
to evaluate the effectiveness of therapy interventions. However, the assessment
of stuttering severity is often tedious and time-consuming, as it relies on
manual analysis of speech samples by trained professionals. Therefore, there is
a growing interest in developing automated methods for assessing stuttering
severity using machine learning and signal processing techniques. These methods
aim to provide objective and efficient assessments of stuttering severity, which
can support SLPs in their clinical practice and improve the overall management
of stuttering.

\begin{figure}[h]
    \centering
    \includegraphics[width=\linewidth]{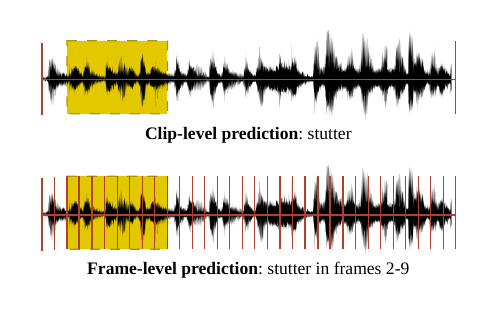}
    \caption{Illustration of the difference between clip-level stuttering
        classification and frame-level stuttering detection. In frame-level
        detection, each short frame of the audio signal is assigned a dysfluency
        label, allowing for the identification of the start and end times of
        stuttering events.}
    \label{fig:frame_clip}
\end{figure}

Interest in automated stuttering assessment research has grown in recent years,
supported by advancements in deep learning and the availability of public
stuttered speech datasets~\cite{toyin_aligning_2026}. Many recent methods use
deep neural networks to learn \emph{stuttering dysfluency} patterns from audio,
text, or multimodal data. Most of these methods perform \emph{clip-level
stuttering classification}, where input audio clips (usually 3--5 seconds long)
are assigned dysfluency labels. However, to assess stuttering severity using
standard metrics, it is necessary to determine the exact duration of stuttering
events. SES requires the total time of stuttering events, while \%SS requires
the number of stuttered syllables. SSI-4 requires the durations of the 3 longest
dysfluencies in addition to \%SS. In a recent study~\cite{toyin_aligning_2026},
both SLPs and people who stutter (PWS) expressed a preference for stuttering
detection systems that would provide dysfluency timestamps, as is common in
audio event detection tasks. One way to achieve this is to move from clip-level
classification to \emph{frame-level stuttering detection}, where very short
frames of the audio signal are assigned dysfluency labels and are then grouped
into stuttering events. This approach allows for the identification of the start
and end times of stuttering events, which is a prerequisite for computing
duration-based severity measures. The difference between the two approaches is
illustrated in Fig.~\ref{fig:frame_clip}.

Frame-level stuttering detection relies on the availability of timestamped or
frame-level labeled stuttering data. This kind of data is scarce, as it requires
extensive manual annotation by trained professionals to determine the onset and
offset of subtle stuttering events~\cite{valente_clinical_2025}. Consequently,
most existing stuttered speech data only contains clip-level labels, which are
easier to obtain and can be produced by non-experts with satisfactory
inter-annotator agreement~\cite{lea_sep28k_2021, bayerl_ksof_2022a,
gong_as70_2024a}. There are only a small number of publicly available datasets
that provide timestamped labels, and they are limited in size and
diversity~\cite{valente_clinical_2025, batra_boli_2025}. Due to the small size
of available timestamped data, there is potential for using weakly-labeled
clip-level data to train frame-level stuttering detection models. Some existing
frame-level methods use techniques such as multiple instance learning (MIL)
\cite{susac_stuttering_2026} or pretraining on synthetic frame-level data
\cite{shih_selfsupervised_2024}. However, it remains unclear how to best utilize
weakly-labeled data and whether such an approach can improve upon
fully-supervised methods.

Another area of stuttering detection that has been identified as under-explored
is multilingual generalization~\cite{toyin_aligning_2026}. Most stuttering
detection methods are only trained or evaluated on a single language, which is
most commonly English. This is a major limitation, as stuttering is a
global phenomenon that affects individuals across different languages and
cultures. Exploring multilingual generalization and adaptation to low-resource
languages is necessary for the wider adoption of stuttering detection systems in
clinical practice.

In this paper, we explore and evaluate frame-level stuttering detection under
varying supervision methods and training data. Our goal is to address practical
challenges that researchers may encounter when building frame-level stuttering
detection methods: how to make the most of limited, heterogeneous data, and
where to focus their data collection efforts to best supplement existing corpora
or adapt to unseen languages. We use previously established model architectures
rather than introducing new ones. To be able to compare results across datasets
with different labeling schemes, we limit the scope of our study to binary
dysfluency detection, which is sufficient to compute duration-based severity
measures, and the studied methods can be extended to multi-class dysfluency
detection where dataset labels are compatible. We evaluate detection performance
using frame- and event-level metrics and, as a step toward clinical use, compare
the SES computed from model output with the SES computed from expert
annotations. Validation against independent clinical severity ratings remains
beyond the scope of this paper. This work aims to answer the following research
questions:

\textbf{RQ1: } Does using weakly-labeled clip-level data improve frame-level
stuttering detection performance compared to fully-supervised methods trained on
limited timestamped data?

\textbf{RQ2: } Is synthetic frame-level data effective for training frame-level
stuttering detection models?

\textbf{RQ3: } To what extent do frame-level stuttering detection methods
generalize across different languages, and is weakly-labeled data effective for
enhancing frame-level performance in low-resource languages?

The contributions of this paper are:
\begin{itemize}
    \item A systematic comparison of supervision strategies (fully-supervised,
    weakly-supervised, mixed, and fully-supervised synthetic-pretraining) for
    frame-level stuttering detection across two frame-level datasets (CASA and
    \KSoFT),
    \item To our knowledge, the first study of cross-language adaptation for
    frame-level stuttering detection (English to German),
    \item We show that training on real stuttered speech outperforms far larger
    amounts of synthetic rule-based strongly-labeled speech,
    \item We show that fine-tuning on weakly-labeled data can improve
    cross-language stuttering detection performance under equal input window
    lengths when strongly-labeled target language data is unavailable,
    \item We show that per-recording SES derived from frame-level detector
    output closely matches SES derived from expert annotations on German data.
\end{itemize}

The rest of the paper is organized as follows. Section~\ref{sec:related_work}
reviews previous work on stuttering detection, including datasets, clip-level
and frame-level methods, and multilingual generalization. Section~\ref{sec:data}
describes the datasets used in our experiments, while Section~\ref{sec:method}
presents the model architectures and training strategies. Section
\ref{sec:experiments} details the experimental setup and presents the results of
each experiment. The results are discussed in Section~\ref{sec:discussion}, and
Section~\ref{sec:conclusion} concludes the paper with a summary of the findings
and suggestions for future work.

\section{Related work}
\label{sec:related_work}

\subsection{Datasets}

The first openly available dataset for stuttering detection was the UCLASS
dataset~\cite{howell_university_2009}, featuring just under an hour of
transcribed and time-aligned audio recordings of 81 children who stutter,
collected in a clinical setting. A major turning point in the development
of stuttering detection methods was the release of the SEP-28k dataset
\cite{lea_sep28k_2021}, which contains over 23 hours of stuttered speech
collected from stuttering podcasts, divided into 3-second clips. SEP-28k
introduced the clip-level labeling scheme that has been widely adopted in
subsequent stuttering detection research, and allowed the training of deep
neural networks on a large amount of data. The authors of \mbox{SEP-28k} also released
compatible labels for FluencyBank~\cite{bernsteinratner_fluency_2018a}, a
dataset containing interview and reading recordings of PWS. A popular
non-English dataset is the KSoF dataset~\cite{bayerl_ksof_2022a}, which contains
approximately 4 hours and 40 minutes of German stuttered speech collected in
therapy sessions with 37 PWS. KSoF is labeled with the same clip-level labels as
SEP-28k, allowing for cross-language experiments. AS-70~\cite{gong_as70_2024a} is
the largest stuttering dataset to date, containing nearly 49 hours of
conversation and voice commands from 70 Mandarin-speaking PWS. The audio is
accompanied by textual transcriptions which include special dysfluency
characters.

The most notable timestamp-labeled stuttering dataset is CASA
\cite{valente_clinical_2025}, which re-labeled FluencyBank recordings with
timestamped dysfluency events by multiple expert annotators. Other timestamped
datasets include Boli~\cite{batra_boli_2025} and the Kannada syllable-level
dataset~\cite{narasingaEnhancingStutteringDetection2024}, although they are
considerably smaller in size.

Efforts are also being made to create synthetic stuttered speech datasets.
Synthetic stuttered events can easily be assigned timestamps since their
locations are known during dataset generation. The first dataset of this kind
was LibriStutter~\cite{kourkounakis_fluentnet_2021a}, created by inserting
artificial dysfluencies into the LibriSpeech dataset. Subsequent synthetic
datasets used text-to-speech (TTS) models to generate more natural-sounding
stuttered speech. Examples of these include VCTK-TTS
\cite{zhou_yolostutter_2024} and LLM-Dys~\cite{zhang_analysis_2025}.

\subsection{Clip-level stuttering classification}

The clip-level stuttering classification task is usually formulated as either a
multi-class or multi-label classification problem, considering that more than
one dysfluency type can occur in a single clip~\cite{bayerl_stutter_2023a}.
Time-delay neural networks (TDNNs) were one of the first deep learning
architectures to be applied to stuttering classification
\cite{sheikh_stutternet_2021}, later enhanced with multiple context blocks
\cite{sheikh_advancing_2023}. A substantial improvement in performance was
achieved by employing pretrained automatic speech recognition (ASR) encoders as
part of the architecture. Early stuttering classification methods of this kind
used a support vector machine (SVM) with wav2vec 2.0 embeddings
\cite{bayerl_influence_2022}. Subsequent models used a fine-tuned wav2vec 2.0
encoder with a multi-task classification head~\cite{bayerl_detecting_2022} or an
attention-based multi-label classification head~\cite{bayerl_stutter_2023a}. A
VGG-19-based model combined with self-attention weights of fine-tuned wav2vec
2.0 embeddings was applied to further improve multi-label performance
\cite{miyahara_stuttering_2025}. Wav2vec 2.0 and HuBERT encoders were applied in
a hypergraph neural network to exploit the different training regimes of both
models~\cite{khanna_multiview_2026}. Fine-tuned Whisper encoders have also been
applied to this task, often employing efficient layer-freezing strategies to
ensure optimal performance while reducing the number of trainable parameters
\cite{batra_exploring_2025, ameer_lmswhisper_2026}. Conformer and BiLSTM models
showed promising results for clip-level multi-label classification on Mandarin
stuttered data~\cite{xue_findings_2024a}. Multimodal approaches have also been
explored, combining audio and text obtained with ASR models, and employing
architectures featuring large language models (LLMs)~\cite{wagner_large_2024}
and retrieval-augmented generation (RAG)~\cite{khanna_stud_2025}.

\subsection{Frame-level stuttering detection}

In contrast to clip-level methods, there have been relatively few studies on
frame-level stuttering detection. YOLO-Stutter~\cite{zhou_yolostutter_2024} is a
multimodal multi-class dysfluency detection model trained on synthetic
stuttering data to detect the boundaries of stuttered speech based on stuttered
speech audio and a reference text. StutterCut~\cite{ghosh_stuttercut_2025a} is a
binary graph clustering method which uses guidance from a Whisper-based
clip-level classifier to segment an input clip into fluent and dysfluent frames.
Both StutterCut and YOLO-Stutter are limited to operating only on
stuttering-positive clips and are not comparable to end-to-end frame-level
methods. Other frame-level methods use MIL to learn frame-level dysfluency
patterns from weak clip-level labels~\cite{harvill_framelevel_2022,
shih_selfsupervised_2024, susac_stuttering_2026}. Some stuttering detection
methods model frame-level dysfluency probabilities~\cite{jiang_fgcl_2024} or
utilize frame-level features with hierarchical graph models
\cite{liyanarachchi_paediatrichgnn_2026b}, but do not directly produce
frame-level dysfluency predictions.

\subsection{Multilingual generalization}

Only a few studies evaluated the performance of clip-level classifiers on
multiple languages~\cite{bayerl_stutter_2023a, changawala_whister_2024,
bayerl_classification_2023}. The latest and most comprehensive multilingual
study proposed a tri-lingual model trained on English, German, and Mandarin data
\cite{haas_multilingual_2026}. It demonstrated that multilingual training can
improve performance on both high-resource and low-resource languages, and that
only a small amount of target language data is needed to achieve good
performance. To our knowledge, multilingual adaptation has not yet been explored
for frame-level stuttering detection.

\section{Data}
\label{sec:data}

\begin{table*}[t]
    \caption{Summary of the datasets used in our experiments.}
    \centering
    \def\arraystretch{1.2}
    \small
    \begin{tabular}{lcccc}
        \hline
        \textbf{Dataset} & \textbf{Size} & \textbf{Language} & \textbf{Label
        type} & \textbf{Real/synthetic speech} \\
        \hline
        CASA & 7 h 25 m & English & Timestamped & Real \\
        SEP-28k-E & 23 h & English & Clip-level & Real \\
        KSoF & 4 h 40 m & German & Clip-level & Real \\
        \KSoFT & 3 h 27 m & German & Timestamped & Real \\
        VCTK-TTS & 141 h & English & Timestamped & Synthetic \\
        \hline
    \end{tabular}
    \label{tab:datasets}
\end{table*}

To test our frame-level stuttering detection methods across different
supervision types and languages, we use four datasets in our experiments:
CASA~\cite{valente_clinical_2025}, SEP-28k~\cite{lea_sep28k_2021},
KSoF/\KSoFT~\cite{bayerl_ksof_2022a}, and VCTK-TTS~\cite{zhou_yolostutter_2024}.
A summary of the datasets is provided in Table~\ref{tab:datasets}. The datasets
differ in terms of the type of dysfluency labels they provide, the language of
the recordings, and whether the recordings are real or synthetic.

\subsection{CASA}

We use the timestamp-labeled CASA (Clinical Annotations for Automatic Stuttering
Severity Assessment) dataset~\cite{valente_clinical_2025} for our English
fully-supervised experiments. CASA is a re-labeled version of the FluencyBank
audio-visual dataset~\cite{bernsteinratner_fluency_2018a}, labeled by three
experienced SLPs using stuttering event onset and offset timestamps. The dataset
contains 1 hour and 10 minutes of reading recordings and 6 hours and 15 minutes
of interview recordings from 36 speakers. The labels include primary dysfluency
types -- syllable repetitions (SR), incomplete syllable repetitions (ISR),
multisyllable unit repetitions (MUR), prolongations (P), and blocks (B), as well
as secondary behaviors -- verbal (V), facial grimaces (FG), head movements (HM),
and movements of the extremities (ME). We use the train/dev/test splits provided
by the dataset authors. The training and development sets contain labels by all
three annotators and labels obtained by three aggregation methods -- best
available user (BAU), smallest average distance (SAD), and multidimensional
annotation scaling (MAS). The test set contains ``gold standard'' labels obtained
by a consensus of all three annotators. We use the MAS-aggregated labels for
training, as they are reported to have the best agreement with ``gold standard''
labels~\cite{valente_clinical_2025}. For binary stuttering detection, we
consider all primary dysfluency types and verbal secondary behaviors as positive
labels. Verbal secondary behaviors in CASA are audible concomitants of
stuttering, such as noisy breathing, whistling, sniffing, or clicking sounds
\cite{valente_clinical_2025}, and do not include interjections or fillers. Other
secondary behaviors are not considered in our experiments, as they only appear
in video recordings and fall outside the scope of our audio-only methods. We
converted the timestamped labels to frame-level labels by dividing each
recording into 20 ms-long frames and assigning a positive label to frames within
dysfluency boundaries. The interview recordings also contain stuttered speech by
the interviewer, which is not labeled. We exclude these segments from the
recordings by muting the audio when the interviewer is speaking, using the
provided exclusion labels.

\subsection{SEP-28k}

As a source of weakly-labeled clip-level data in English, we use the SEP-28k
dataset~\cite{lea_sep28k_2021}. SEP-28k contains 23 hours of stuttered speech
collected from stuttering podcasts, divided into 3-second clips. We use the
SEP-28k-E split~\cite{bayerl_influence_2022}, which divides the dataset into
speaker-disjoint train/dev/test splits. The train split contains the four most
dominant speakers, while the development and test splits equally divide the
remaining speakers. This split ensures that models learn speaker-independent
features and allows for standardized evaluation. The dataset was labeled by 3
non-expert annotators with the following dysfluency types: blocks,
prolongations, sound repetitions, word repetitions, and interjections. Each clip
can be labeled by each annotator with multiple dysfluency labels. For binary
stuttering detection, we consider a clip positive if any of the dysfluency
labels received 2 or more votes from the annotators. We exclude the interjection
label from this consideration, as the label does not distinguish
stuttering-related interjections from ordinary fillers, which are treated as
negative in the other datasets.

\subsection{KSoF}

KSoF (Kassel State of Fluency)~\cite{bayerl_ksof_2022a} is a German stuttered speech dataset containing 4 hours and 40 minutes of audio recordings collected from 37 PWS during therapy sessions.
The recordings were collected both before and after an intensive stuttering therapy program.
Recordings collected after therapy also contain modified speech produced by PWS using a fluency shaping technique.
From the original recordings, 3-second clips with an overlap of 1.5 seconds were extracted.
The clips were subsequently labeled by three non-expert annotators using labels compatible with SEP-28k and made available for scientific research.
The dataset provides a suggested speaker-disjoint train/dev/test split.

For this work, we acquired the 214 original recordings from which the KSoF clip-level dataset was derived, including transcripts and timestamped annotations, as described and used in~\cite{bayerl_automated_2020}.
Each recording in this timestamped dataset was annotated by a single expert SLP. 
The annotations distinguish dysfluent speech, silent blocks, modified speech, functional disfluencies, natural pauses, and background noise.
We refer to this dataset as KSoF-Timestamped (\KSoFT) throughout this paper.

For binary stuttering detection on \KSoFT, we consider dysfluent speech and silent blocks as positive, while all other labels are considered negative.
The timestamped labels were converted to frame-level labels using the same procedure as for CASA.
For the clip-level KSoF dataset, we apply the same binary labeling procedure as for SEP-28k: a clip is considered positive if any dysfluency label, excluding interjections, received at least two annotator votes.
We create speaker-disjoint train/dev/test splits for \KSoFT by assigning each speaker to the same split as in the KSoF clip-level dataset.
This ensures consistent speaker partitions across both dataset representations and prevents speaker leakage across splits when training weakly-supervised models.
In our experiments, we use both the clip-level KSoF dataset and the timestamped \KSoFT dataset.

\subsection{VCTK-TTS}

VCTK-TTS~\cite{zhou_yolostutter_2024} is a synthetic stuttered speech dataset.
It was created by inserting lexical dysfluencies into the phone-level
transcripts of the VCTK speech corpus. Then, the VITS text-to-speech model was
applied to generate speech from dysfluent transcripts. This method resulted in
more natural-sounding stuttered speech compared to previous methods of
generating synthetic stuttered speech by inserting dysfluencies in the audio
domain. The dataset contains recordings from 109 speakers with the following
dysfluency types: prolongation, block, replacement, word repetition, phone
repetition, missing word, and missing phone. We discard the samples containing
replacements and missing words or phones, as these dysfluencies do not appear in
the other datasets, which leaves us with 141 hours of audio. The dataset was
divided into clips with durations between 0.7 and 19.3 seconds. Each phone or
word in the transcript is timestamped and assigned a fluent or dysfluency label,
which we use to derive frame-level dysfluency labels. We randomly select 10\% of the
clips for the development set, and use the remaining clips for training.

\subsection{Ethics and data access}

This work uses only existing datasets; no new recordings were collected and no
contact with participants took place. Ethics approval and informed consent for
the recordings were obtained by the creators of the original datasets
\cite{bernsteinratner_fluency_2018a, lea_sep28k_2021, bayerl_ksof_2022a,
zhou_yolostutter_2024}. The CASA annotations~\cite{valente_clinical_2025} and
SEP-28k are publicly released for research, and the FluencyBank recordings
underlying CASA are accessed through TalkBank under its terms of use. The
original KSoF recordings and timestamped annotations used to create \KSoFT were
obtained from the governing institution under the data use agreement required
for access to the KSoF dataset, which permits their use for scientific research.
As this work is a secondary analysis of previously consented data within the
terms of these agreements, no additional institutional review was conducted.

\section{Method}
\label{sec:method}

To learn frame-level stuttering detection from strongly- and weakly-labeled
data, we use two model architectures: a pure frame-level classifier built on top
of a Whisper speech encoder, and a hybrid multiple instance neural network
(MINN) model with both frame-level and clip-level classification outputs. Both
models utilize transfer learning via a fine-tuned Whisper encoder component to
extract meaningful acoustic features from the input audio.

\subsection{Whisper encoder}

Whisper~\cite{radford_robust_2023} is a Transformer-based encoder-decoder model
for ASR and speech translation. It was trained on 680,000 hours of multilingual
and multitask supervised data collected from the web, spanning 96 languages, as
well as translation tasks into English. This large-scale training paradigm
allows Whisper to generalize across domains, speakers, accents, and background
noise conditions without any dataset-specific fine-tuning, making it a popular
choice as a general-purpose speech feature extractor.

Whisper follows a Transformer encoder-decoder architecture. The encoder and
decoder are of equal width and depth, and are scaled jointly across five model
sizes, ranging from 39M (tiny) to 1550M (large) parameters. During training, the
model is optimized on several tasks, including multilingual speech recognition,
speech translation, spoken language identification, and voice activity
detection. All tasks are cast as a single sequence-to-sequence problem, with
special tokens prepended to the decoder input sequence to specify the task and
target language.

To exploit Whisper's learned acoustic and language representations in a transfer
learning setting for dysfluency detection, we discard the decoder and use the
encoder as a component of our models. The encoder input is computed from audio
resampled to 16 kHz. An 80-channel log-magnitude Mel spectrogram is extracted
using 25 ms windows with a 10 ms stride, resulting in a frame rate of 100 frames
per second.

The Mel spectrogram $X \in \mathbb{R}^{T' \times 80}$, where $T'$ denotes the
number of input frames, is first processed by two 1-dimensional
convolutional layers, each followed by a GELU activation:
\begin{align}
H_0 &= \mathrm{GELU}\big(\mathrm{Conv1D}_{1}(X)\big), \\
H_1 &= \mathrm{GELU}\big(\mathrm{Conv1D}_{2,\,s=2}(H_0)\big).
\end{align}
The first convolution preserves the input frame rate, while the second uses
a stride of 2, downsampling the sequence by a factor of two and yielding a
final encoder frame rate of 50 frames per second, i.e., one encoder frame
every 20 ms. Sinusoidal positional embeddings $P \in \mathbb{R}^{T \times
d}$ are added to the output of this convolutional stem,
\begin{equation}
Z_0 = H_1 + P,
\end{equation}
with
\begin{align}
P_{(pos,\,2i)} &= \sin\!\left(\frac{pos}{10000^{2i/d}}\right), \\
P_{(pos,\,2i+1)} &= \cos\!\left(\frac{pos}{10000^{2i/d}}\right),
\end{align}
where $pos$ denotes the frame index and $d$ the model dimension. The
resulting sequence is passed through a stack of $L$ pre-activation
Transformer encoder blocks, each consisting of a multi-head self-attention
layer and a position-wise feed-forward layer, both preceded by layer
normalization and wrapped in residual connections:
\begin{align}
Z'_l &= Z_{l-1} + \mathrm{MHSA}\big(\mathrm{LayerNorm}(Z_{l-1})\big), \\
Z_l &= Z'_l + \mathrm{FFN}\big(\mathrm{LayerNorm}(Z'_l)\big),
\end{align}
for $l = 1, \dots, L$, where multi-head self-attention is computed as
\begin{equation}
\mathrm{MHSA}(Q,K,V) = \mathrm{Concat}(\mathrm{head}_1, \dots,
\mathrm{head}_h)\, W^O,
\end{equation}
with each attention head given by
\begin{equation}
\mathrm{head}_i = \mathrm{softmax}\!\left(\frac{Q W_i^Q (K W_i^K)^\top}
{\sqrt{d_k}}\right) V W_i^V.
\end{equation}
A final layer normalization is applied to the output of the last block,
\begin{equation}
E = \mathrm{LayerNorm}(Z_L),
\end{equation}
producing the sequence of encoder hidden states $E \in \mathbb{R}^{T
\times d}$ that we use as our acoustic feature representation.

Because the encoder is optimized to produce representations that support
accurate transcription across a wide range of languages, speakers, and recording
conditions, its hidden states encode fine-grained information about
pronunciation, timing, and voice quality that goes beyond what is strictly
required for word-level transcription. This makes the Whisper encoder well
suited as an off-the-shelf feature extractor for paralinguistic tasks such as
stuttering and dysfluency detection, where subtle temporal and phonetic cues are
critical.

Previous stuttering classification studies revealed that Whisper's encoder
layers encode different levels of acoustic and linguistic information suitable
for dysfluency classification. Predominantly acoustic features such as blocks,
prolongations, and sound repetitions are best represented in the lower encoder
layers, while higher layers capture more abstract linguistic features such as
word repetitions and interjections~\cite{batra_exploring_2025}. Likewise,
freezing the lower Transformer layers of the encoder and fine-tuning only the
top three layers was found to be effective at reducing the number of trainable
parameters while maintaining good performance~\cite{ameer_whisper_2026}.
Whisper-based models also showed solid multilingual stuttering classification
performance~\cite{changawala_whister_2024}. In our previous work, we found that
Whisper-based MINN models are better at learning frame-level dysfluency patterns
from weakly-labeled data than other pretrained speech encoders such as wav2vec
2.0 and WavLM~\cite{susac_stuttering_2026}. Therefore, we argue that using the
Whisper encoder as a fine-tuned feature extractor in both of our frame-level
stuttering detection models would lead to improved performance.

\subsection{Frame-level classifier}

\begin{figure*}[t]
    \centering
    \subfigure[Frame-level model]{
        \includegraphics[width=0.8\linewidth]{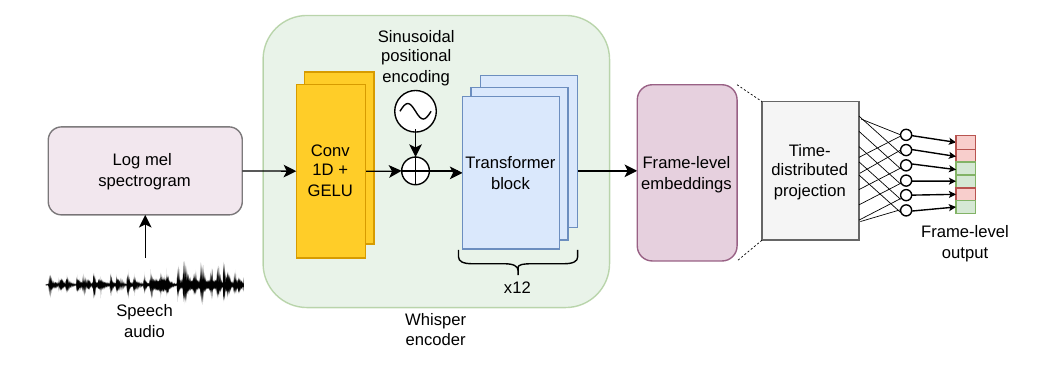}
        \label{fig:frame_lvl_model}
    }
    \hfil
    \subfigure[MINN model]{
        \includegraphics[width=\linewidth]{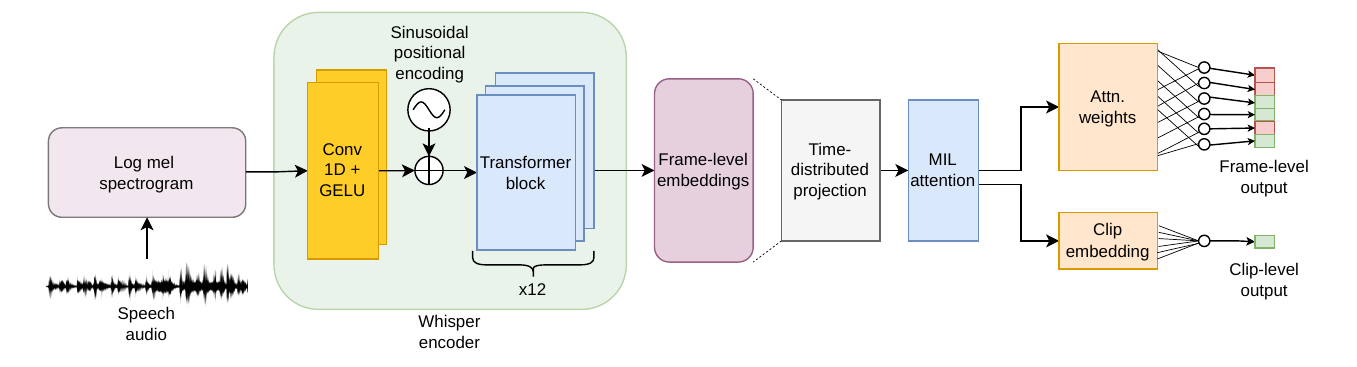}
        \label{fig:minn_model}
    } \caption{Frame-level stuttering detection models used in this study. Both
    models use a fine-tuned Whisper encoder to extract acoustic features from
    the input audio. The frame-level model (a) produces frame-level dysfluency
    predictions with $T$ timesteps, which allows it to be trained on timestamped
    data. The MINN model (b) produces both frame-level and clip-level dysfluency
    predictions, and can be trained on both timestamped and weakly-labeled
    clip-level data.}
\end{figure*}

The first model is a frame-level classifier that takes the sequence of
fine-tuned Whisper encoder embeddings $E \in \mathbb{R}^{T \times d}$ as input.
The classifier takes advantage of Whisper's contextualized sequence embeddings,
preserving the temporal structure of the input sequence to produce frame-level
dysfluency predictions. The frame-level embeddings are passed through two
time-distributed fully-connected projection layers with 256 and 128 units,
respectively, and leaky ReLU activations. Finally, a time-distributed sigmoid
output layer produces the frame-level dysfluency probabilities $\mathbf{p}_f \in
[0, 1]^{T}$. The architecture of the frame-level classifier is displayed in
Fig.~\ref{fig:frame_lvl_model}.

\subsection{Attention-based MIL classifier}
\label{sec:minn}

Although the frame-level classifier can be trained on timestamped data, its
output is not suitable for training on weakly-labeled clip-level data. In our
previous work~\cite{susac_stuttering_2026}, we proposed a hybrid MINN model that
can be trained on weakly-labeled clip-level data while still producing
frame-level predictions. MIL is a weakly-supervised learning paradigm that
allows models to learn from sets of instances (bags) with only bag-level labels
\cite{wang_revisiting_2018}. In the context of stuttering detection, each audio
clip can be considered a bag of frames, where the clip-level label indicates
whether at least one frame in the clip contains a stuttering dysfluency. 

Most MINN architectures follow either the instance-based or the embedding-based
approach. The instance-based approach produces a prediction for each instance.
These instance-level predictions are then aggregated into a bag-level prediction
by a pooling function, most commonly a maximum or mean pooling function. Our
MINN model follows the embedding-based MIL approach, where the model learns to
produce a bag-level embedding $\mathbf{z}$ from the instance-level embeddings
$\{\mathbf{d}_1, \ldots, \mathbf{d}_T\}$ using a learnable pooling operator $h$.
The MINN model is trained to minimize the loss on clip-level outputs produced by
the classification function $g$: 
\begin{equation}
    \hat{Y} = g(\mathbf{z}), 
    \quad \mathbf{z} = h(\mathbf{d}_1, \mathbf{d}_2, \ldots, \mathbf{d}_T).
\end{equation}
We use MIL attention introduced by~\cite{ilse_attentionbased_2018} as a pooling operator:
\begin{equation}
    \mathbf{z} = \sum_{i=1}^{T} a_i \mathbf{d}_i, \quad 
    a_i = \frac{\exp(\mathbf{w}^\top \tanh(\mathbf{V} \mathbf{d}_i^\top))}{\sum_{j=1}^{T} \exp(\mathbf{w}^\top \tanh(\mathbf{V} \mathbf{d}_j^\top))}
\end{equation}
where $\mathbf{V} \in \mathbb{R}^{128 \times 128}$ and $\mathbf{w} \in
\mathbb{R}^{128}$ are learnable parameters of the attention operator, and $a_i$
is the attention weight of frame $i$. The attention operator is implemented as
two fully-connected layers with 128 and 1 units and a $\tanh$ nonlinearity,
applied to each of the $T$ frame representations to produce $T$ attention
weights that are normalized with a softmax function. The attention weights of
the operator have been shown to identify key frames that contribute to a
positive clip-level classification~\cite{ilse_attentionbased_2018}. Thus, the
frame-level outputs can be implicitly learned by the attention weights of the
pooling operator. Our previous work~\cite{susac_stuttering_2026} showed that the
attention weights of the MINN model can be effectively used to produce
frame-level dysfluency predictions from weakly-labeled data. It further showed
that the attention-pooling embedding-based MINN architecture outperforms the
instance-based approach for frame-level stuttering detection. Therefore, we use
the embedding-based MINN architecture as a basis for our weak and
mixed-supervision experiments.

The MINN model architecture is displayed in Fig.~\ref{fig:minn_model}. Like the
frame-level classifier, the MINN model takes the sequence of Whisper encoder
frame embeddings $E \in \mathbb{R}^{T \times d}$ as input. The frame embeddings
are passed through a projector with two time-distributed fully-connected layers
with 256 and 128 units and leaky ReLU activations, producing a frame-level
representation $\mathbf{d}_i$. Next, a MIL attention pooling operator is applied
that produces a clip-level representation $\mathbf{z}$ and a $T$-dimensional
frame-level vector of attention weights. The clip-level representation
$\mathbf{z}$ is passed through a fully-connected layer with sigmoid activation
to produce the clip-level dysfluency probability $p_c \in [0, 1]$.

Frame-level inference is performed by applying a sigmoid activation function to
the unnormalized attention weights (weight values before applying the softmax
function) to produce a frame-level probability sequence $\mathbf{p}_f \in [0,
1]^{T}$. The unnormalized attention weights are used because the softmax
function might lower the weight value of longer dysfluencies by forcing the
attention weights to sum to 1. By using the unnormalized attention weights, we
ensure that the weights for positively identified long dysfluencies do not fall
under the threshold. When the MINN model is trained with clip-level labels only,
the softmax normalization makes the attention scores invariant to a common
additive shift, so their absolute scale, and therefore the meaning of a fixed
threshold on $\mathbf{p}_f$, is not determined by the training objective. When
the frame-level output is also trained with the frame-level loss, as in mixed
supervision (Section~\ref{sec:mixed_supervision}), its scale is anchored by the
frame-level labels.

\subsection{Loss functions}

A weighted binary cross-entropy loss function is used for frame-level and
clip-level outputs of the models. Positive class weighting is applied to address
the imbalance between positive and negative samples, as stuttered speech is
relatively rare compared to fluent speech and does not appear as often in the
training dataset. For the clip-level outputs, the loss is computed as:
\begin{equation}
    \mathcal{L}_c = -\frac{1}{N} \sum_{j=1}^{N} 
        \left[w_{p,c} y_j \log(p_{c,j}) + (1 - y_j) \log(1 - p_{c,j})\right],
\end{equation}
\begin{equation}
    w_{p,c} = \frac{N^{-}}{N^{+}},
\end{equation}
where $N$ is the number of clips in the batch, $y_j \in \{0, 1\}$ is the ground
truth label for clip $j$, $p_{c,j}$ is the predicted clip-level probability, and
$w_{p,c}$ the weight of the positive class. $w_{p,c}$ is computed as the ratio of the
number of negative samples $N^{-}$ to the number of positive samples $N^{+}$ in
the training dataset. The frame-level loss is computed similarly across all
frames in the batch:
\begin{equation}
    \mathcal{L}_f = -\frac{1}{M} \sum_{i=1}^{M} 
        \left[w_{p,f} y_i \log(p_{f,i}) + (1 - y_i) \log(1 - p_{f,i})\right],
\end{equation}
where $M$ is the number of frames in the batch, $y_i \in \{0, 1\}$ is the ground
truth label for frame $i$, and $p_{f,i}$ is the predicted frame-level
probability. The positive class weight $w_{p,f}$ is computed analogously to
$w_{p,c}$ by taking the ratio of negative to positive frames in the training
dataset.

\section{Experiments and Results}
\label{sec:experiments}

\subsection{Experimental setup}

For all experiments, we use the Whisper-small encoder with 12 Transformer blocks
and 88M trainable parameters. We fine-tune the whole encoder together with the
classifier components. The models are trained using the AdamW optimizer, with a
learning rate of $5\times 10^{-5}$, and a batch size of 16, following
the recommendations of previous Whisper stuttering classification studies
\cite{ameer_whisper_2026}. The models are trained for a maximum of 20 epochs,
and the best model is selected based on the lowest development set loss. We
apply early stopping once the development set loss stops decreasing for 3
epochs. When fine-tuning an already trained model on a second dataset, we use a
lower learning rate of $1\times 10^{-5}$. We use a fixed threshold of 0.5 for
both frame-level and clip-level predictions. The models are implemented in
PyTorch and trained on a single NVIDIA A100 GPU. All experiments are single runs
with the same random seed.

Permutation tests are used to determine the statistical significance of F1-score
differences when making pairwise model comparisons. Following the block
resampling principle for dependent data~\cite{kunsch_jackknife_1989}, 3-second
blocks of frame-level predictions are permuted 1000 times between the two models
being compared, and the F1-score difference is recomputed. The p-value is
computed as the proportion of permutations where the F1-score difference between
the two models is greater than or equal to the observed F1-score difference. The
block length keeps local temporal structure, including most dysfluency events,
intact within each block. We chose a p-value of 0.05 as the statistical
significance threshold. This test captures the variability due to the finite
test set, conditional on the trained models, but not the variability across
training runs, which we could not quantify because each configuration was
trained once. We therefore interpret small differences cautiously, even when
they are statistically significant.

\begin{table*}[t]
    \caption{Frame-level stuttering detection results of the fully-supervised
    models. Binary frame F1-score and event F1-score are reported on the CASA
    and \KSoFT datasets. Bold values mark the best results for each dataset.}
    \centering
    \def\arraystretch{1.2}
    \small
    \begin{tabular}{lccccc}
        \hline
        \multirow{2}{*}{\textbf{Train data}} & \multirow{2}{*}{\textbf{Input length}} & \multicolumn{2}{c}{\textbf{CASA}}  & \multicolumn{2}{c}{\textbf{KSoF-T}} \\
         &  & \textbf{Frame F1} & \textbf{Event F1} & \textbf{Frame F1} & \textbf{Event F1} \\
        \hline
        CASA & 30 s & \textbf{0.79} & \textbf{0.66} & \textbf{0.69} & 0.57 \\
        KSoF-T & 30 s & 0.71 & 0.48 & \textbf{0.69} & \textbf{0.61} \\
        CASA & 3 s & 0.77 & 0.65 & 0.34 & 0.30 \\
        KSoF-T & 3 s & 0.41 & 0.41 & 0.34 & 0.39 \\
        \hline
    \end{tabular}
    \label{tab:fully_supervised_results}
\end{table*}

\begin{table*}[t]
    \caption{Results of weak-supervision and mixed-supervision experiments. All
     models are pretrained on the weakly-labeled SEP-28k-E dataset with an
     input window length of 3 seconds. Bold values indicate a statistically
     significant improvement over the equivalent fully-supervised model. The
     first row (weak supervision only) corresponds to the method
     of~\cite{susac_stuttering_2026}.}
    \centering
    \def\arraystretch{1.2}
    \small
    \begin{tabular}{lccccc}
        \hline
        \multirow{2}{*}{\textbf{Fine-tuning data}} &
        \multirow{2}{*}{\textbf{Supervision}} &
        \multicolumn{2}{c}{\textbf{CASA}}  & \multicolumn{2}{c}{\textbf{KSoF-T}} \\
         &  & \textbf{Frame F1} & \textbf{Event F1} & \textbf{Frame F1} &
         \textbf{Event F1} \\
        \hline
        None & Weak & 0.63 & 0.27 & 0.19 & 0.09 \\
        CASA & Mixed & 0.70 & 0.61 & \textbf{0.41} & \textbf{0.39} \\
        KSoF-T & Mixed & \textbf{0.47} & \textbf{0.45} & 0.34 & 0.40 \\
        \hline
    \end{tabular}
    \label{tab:mixed_supervision_results}
\end{table*}

\subsection{Evaluation metrics}

As the task of frame-level stuttering detection can be considered a type of
sound event detection task, we adopt the evaluation metrics commonly used in
sound event detection: segment-based metrics and event-based metrics,
implemented by the sed\_eval toolkit~\cite{mesaros_metrics_2016}.

\emph{Segment-based metrics} are computed by dividing the audio into
fixed-length segments -- 20 ms in our experiments, corresponding to the frame
rate of the Whisper encoder -- and comparing the predicted and ground truth
labels for each segment. The most common segment-based metrics in sound event
detection include precision, recall, and F1-score. \emph{Event-based metrics}
are calculated by comparing predicted and ground truth events, where an event is
defined as a contiguous sequence of positive segments. As it is hard to achieve
perfect alignment between predicted and ground truth events, event-based metrics
allow for event matching with a tolerance window or a collar for event onset and
offset times. This also allows the metrics to account for inexact event
labeling. The collar length is determined using a measure of dysfluency onset
disagreement between the annotators on the CASA dataset. We calculate the
differences between individual annotator onset times and the clustered event
onset time, and take the 90th percentile value to avoid large outliers. This
results in a collar length of 686 ms. Before calculating the event-based
metrics, we perform a post-processing step which merges events that are very
close together and removes short spurious events. The threshold for the merge
gap and minimum event length is set to 130 ms, corresponding to the minimum
dysfluency length in the annotator consensus CASA labels. A predicted event that
matches a reference event within the collar is considered a true positive. A
predicted event that does not match any reference event is considered a false
positive, and a reference event that does not match any predicted event is
considered a false negative. Event-based metrics have no meaningful true
negatives, but this still allows for metrics such as precision, recall, and
F1-score to be computed.

We compare the results between our experiments primarily on frame-level
F1-score. Frame-level F1-score helps capture the performance of our models in
finely identifying dysfluency locations and durations, without relying on any
tolerance thresholds. It is also what our models are optimizing for during
training via the frame-level cross-entropy loss. We also include event-level
F1-score to get a sense of the onset and offset detection performance.

\subsection{Fully-supervised training}

The purpose of the fully-supervised training experiments is to establish a
baseline for frame-level stuttering detection on strongly-labeled timestamped
data, against which the weakly-supervised, mixed-supervision, and
synthetic-pretraining strategies are compared. We train the frame-level
classifier on CASA and \KSoFT datasets, and evaluate the models on both of their
corresponding test sets and across datasets. To test the influence of the input
window length, we train models with input window lengths of 3 and 30 seconds.
The 3-second window length is chosen to match the clip length of the
weakly-labeled datasets for a fair comparison, while the 30-second window length
is chosen to provide more context for the model to learn from. The input clips
do not overlap, ensuring each frame is only seen once per training epoch or
evaluation. The results of this experiment are shown in
Table~\ref{tab:fully_supervised_results}. Models trained with a 30-second input
window length generally achieve better frame-level performance on both datasets
than models trained with a 3-second input window length.

\subsection{Weakly-supervised training}

Weakly-supervised training experiments are designed to evaluate the model's
ability to learn frame-level dysfluency patterns from a larger quantity of
clip-level data in comparison with limited frame-level data. The
weakly-supervised models also serve as a foundation for the mixed-supervision
experiments. We train a MINN model on the English clip-level SEP-28k-E dataset
and evaluate it on timestamped CASA and \KSoFT test sets. This configuration
follows the setup of the weakly-supervised model in our previous work
\cite{susac_stuttering_2026}, re-trained and evaluated on the data splits,
labels, and metrics used in this paper. The model is trained with an input
window length of 3 seconds to match the clip length of the weakly-labeled
dataset. The results of this experiment are shown in Table
\ref{tab:mixed_supervision_results}. The weakly-supervised model achieves a
frame-level F1-score of 0.63 on the CASA dataset, demonstrating that the model
can learn from weakly-labeled data well enough to generalize moderately across
same-language datasets. On \KSoFT, however, the weakly-supervised model trained
on SEP-28k-E does not generalize as well, achieving a frame-level F1-score of
only 0.19 and an event-level F1-score of 0.09.

\subsection{Mixed-supervision training}
\label{sec:mixed_supervision}

We hypothesize that combining weakly-supervised with fully-supervised training
could compensate for the disadvantages of clip-level supervision (limited
temporal resolution and lack of dysfluency localization) and frame-level
supervision (limited data availability). This strategy is well established in
audio event detection, where weakly-labeled non-synthetic recordings are
sometimes combined with strongly-labeled synthetic data
\cite{turpault_sound_2019}. To test this hypothesis, we designed a
mixed-supervision experiment where we first pretrain the MINN model on the
weakly-labeled SEP-28k-E dataset (using the clip-level loss $\mathcal{L}_c$),
and then fine-tune its frame-level output on the timestamped CASA and \KSoFT
datasets (using the frame-level loss $\mathcal{L}_f$). Each mixed-supervision
model is evaluated on both CASA and \KSoFT to test whether mixed supervision
improves within-corpus and cross-corpus performance. The results of this
experiment are shown in Table~\ref{tab:mixed_supervision_results} and compared
with the fully-supervised models with 3-second input windows in Table
\ref{tab:fully_supervised_results}. The addition of SEP-28k-E data to CASA via
mixed-supervision training does not improve performance beyond the
fully-supervised approach on CASA; instead, the frame/event-level F1-score drops
from 0.77/0.65 to 0.70/0.61 ($p$ < 0.01 for both metrics). However, the
F1-scores of the same model on \KSoFT are improved from 0.34/0.30 to 0.41/0.39
($p$ < 0.01). The mixed-supervision approach using SEP-28k-E and \KSoFT data
does not significantly improve the frame-level or event-level F1-score on
\KSoFT. The cross-corpus performance of this model is improved on CASA, with a
frame/event-level F1-score increase from 0.41/0.41 to 0.47/0.45 ($p$ < 0.01).

\subsection{Synthetic frame-level pretraining}

Since timestamped stuttering data is scarce and expensive to obtain, we also
explore the use of synthetic stuttered speech data to learn stuttered speech
features from a larger dataset. We hypothesize that the large amount of
frame-level data could help the model learn more generalizable frame-level
representations. On the other hand, synthetic data may not be as representative
of real stuttered speech as weakly-labeled data, which could lead to worse
generalization to non-synthetic data. To test this hypothesis, we first trained
the frame-level model on the synthetic VCTK-TTS dataset using full frame-level
supervision. The model is trained with a 30-second input window, as the
fully-supervised experiments on non-synthetic data show that longer input
windows lead to better performance. We evaluate this model on CASA and \KSoFT
test sets to determine how well purely synthetic data can generalize to real
stuttered speech. The model is subsequently fine-tuned on non-synthetic CASA and
\KSoFT datasets and re-evaluated on the respective test sets. The results are
shown in Table~\ref{tab:synthetic_results}. The model trained on synthetic data
achieves a frame-level F1-score of 0.44 on CASA and 0.17 on \KSoFT, which is
lower than the fully-supervised models trained on a smaller amount of in-domain
non-synthetic data. After fine-tuning on non-synthetic data, the performance
improves to 0.69 frame F1 on CASA and 0.27 frame F1 on \KSoFT, but remains lower
than that of non-synthetic models ($p$ < 0.01 in both cases). Unlike the
mixed-supervision experiments, the addition of synthetic data does not improve
the cross-corpus performance on either CASA or \KSoFT.

\begin{table}[ht]
    \caption{Results of synthetic pretraining on the VCTK-TTS dataset. The model
        is trained with a 30-second input window and evaluated on CASA and \KSoFT
        test sets.}
    \centering
    \def\arraystretch{1.2}
    \small
    \addtolength{\tabcolsep}{-0.3em}
    \begin{tabular}{lcccc}
        \hline
        \multirow{2}{*}{\textbf{Fine-tuning data}} & \multicolumn{2}{c}{\textbf{CASA}}  & \multicolumn{2}{c}{\textbf{KSoF-T}} \\
         & \textbf{Frame F1} & \textbf{Event F1} & \textbf{Frame F1} & \textbf{Event F1} \\
        \hline
        None & 0.44 & 0.23 & 0.17 & 0.12 \\
        CASA & 0.69 & 0.38 & 0.31 & 0.23 \\
        KSoF-T & 0.45 & 0.29 & 0.27 & 0.25 \\
        \hline
    \end{tabular}
    \label{tab:synthetic_results}
\end{table}

\subsection{Cross-language adaptation}

\begin{table*}[ht]
    \caption{Cross-language adaptation results on the \KSoFT dataset. Bold values mark the best results for each input length.}
    \centering
    \def\arraystretch{1.2}
    \small
    \begin{tabular}{lccccc}
        \hline
        \textbf{Model} & \textbf{Train data} & \textbf{Fine-tuning data} &
        \textbf{Input length} & \textbf{Frame F1} & \textbf{Event F1} \\
        \hline
        Frame-lvl. & CASA & None & 30 s & 0.69 & 0.57 \\
        Frame-lvl. & KSoF-T & None & 30 s & 0.69 & \textbf{0.61} \\
        Frame-lvl. & CASA & KSoF-T & 30 s & \textbf{0.73} & \textbf{0.61} \\
        \cline{1-6}
        Frame-lvl. & CASA & None & 3 s & 0.34 & 0.30 \\
        Frame-lvl. & KSoF-T & None & 3 s & 0.34 & 0.39 \\
        MINN & KSoF & None & 3 s & 0.30 & 0.19 \\
        Frame-lvl. & CASA & KSoF-T & 3 s & \textbf{0.44} & \textbf{0.49} \\
        MINN & CASA & KSoF & 3 s & \textbf{0.44} & 0.40 \\
        \hline
    \end{tabular}
    \label{tab:cross_language_results}
\end{table*}

For applications in multilingual or low-resource language settings, some form of
cross-language adaptation could be useful to improve performance in the target
domain. The adaptation methods that can be used depend on the available data in
the target language. If a sufficient amount of strongly-labeled data is
available, a classifier can be trained from scratch to learn the stuttering
patterns specific to the target language. However, for low-resource languages,
only a smaller amount of labeled data may be available. In this case, a model
that has already been trained on a related high-resource language can be
fine-tuned on target language data to take advantage of the already learned
stuttered speech features. The target-language data might be labeled with
timestamped dysfluencies or labeled at the clip level, which determines if
fully-supervised or weakly-supervised training is the appropriate approach.
Since timestamped labels can be expensive and time-consuming to produce, the
experiments in this section explore whether weakly-labeled data can be used to
improve cross-language performance even when timestamped data is not available,
and how big the gap between the two fine-tuning methods really is.

We use the clip-level KSoF and the frame-level \KSoFT datasets to evaluate the
cross-language adaptation performance of our models. We focus on the scenario of
low-resource language adaptation. The models are first pretrained on the
English CASA dataset, and then fine-tuned on the German KSoF or \KSoFT dataset. When
fine-tuning on clip-level data, the mixed-supervision approach is different from
the one used in Section~\ref{sec:mixed_supervision}, as the model is first
trained on frame-level data and then fine-tuned on clip-level data. The results
of this experiment are shown in Table~\ref{tab:cross_language_results}. We
compare the results of fully-supervised fine-tuning on the frame-level \KSoFT
dataset with weakly-supervised fine-tuning on the clip-level KSoF dataset. The
results of the models trained exclusively on CASA or \KSoFT from Table
\ref{tab:fully_supervised_results} are also included for reference.

The best overall results on the \KSoFT dataset were achieved by the model
pretrained on CASA and fine-tuned on \KSoFT with frame-level supervision and an
input length of 30 seconds. This method achieves a higher frame F1-score than
the models trained exclusively on CASA or \KSoFT ($p$ < 0.01 in both cases). For
a fair direct comparison between the fully-supervised and mixed-supervision
fine-tuning methods, we consider the models with an input length of 3 seconds,
which is the same as the clip length of the weakly-labeled KSoF dataset. Here,
the model pretrained on CASA and fine-tuned on \KSoFT with frame-level
supervision also performs best, achieving a frame-level F1-score of 0.44 and an
event-level F1-score of 0.49. The mixed-supervision model, fine-tuned on KSoF
clip-level labels, matches the best frame-level F1-score (no significant
difference, $p \approx$ 0.47), but with a lower event-level F1-score ($p$ <
0.01).

\subsection{Architecture ablation}

An ablation experiment was conducted to determine whether the performance of the
models is impacted by the choice of the pretrained foundation encoder. The
Whisper encoder is chosen due to its strong performance in our previous
weakly-supervised stuttering detection experiments~\cite{susac_stuttering_2026}
and related clip-level stuttering classification tasks
\cite{changawala_whister_2024, ameer_whisper_2026}. For the ablation experiment,
the Whisper encoder is replaced with the wav2vec 2.0-large encoder with 315M
trainable parameters. Wav2vec 2.0-large showed strong performance when used as a
fine-tuned feature extractor in clip-level stuttering classification tasks
\cite{bayerl_stutter_2023a, haas_multilingual_2026, miyahara_stuttering_2025}.
The Whisper-medium variant (304M parameters) is also included in this experiment
to determine whether a larger encoder could improve frame-level
performance. Furthermore, we test the performance of different pretrained
encoders across 3- and 30-second input windows. Whisper is pretrained for ASR
on 30-second audio segments~\cite{radford_robust_2023}, which might bias our
conclusions about 30-second input windows performing better than 3-second ones.
Wav2vec 2.0 is pretrained on masked audio segments of variable length, with a
maximum length of 20 seconds for the large variant~\cite{baevski_wav2vec_2020a}.
We repeat the fully-supervised in-domain experiments on CASA and report the
results in Table~\ref{tab:ablation_encoder}.

The results show that increasing the size of the pretrained Whisper encoder
does not substantially improve the results. Using the Whisper-medium encoder
results in a marginally higher frame F1-score compared to the Whisper-small
encoder when 30-second inputs are used ($p$ < 0.01), but this also leads to a
more pronounced drop in event F1-score ($p$ < 0.01). When 3-second inputs are
used, there is no statistically significant difference between the
Whisper-medium and Whisper-small encoders. The wav2vec 2.0-large encoder with
30-second input windows performs similarly to the Whisper encoders, but the
model with 3-second input windows performs significantly worse ($p$ < 0.01).

\begin{table}[ht]
    \caption{Ablation experiments on the choice of pretrained encoder and input
        window length. The models are trained on CASA with full supervision and
        evaluated on the CASA test set.}
    \centering
    \def\arraystretch{1.2}
    \small
    \begin{tabular}{lccc}
        \hline
        \textbf{Encoder} & \textbf{Input length} & \textbf{Frame F1} & \textbf{Event F1} \\
        \hline
        Whisper-medium & 30 s & 0.81 & 0.52 \\
        Whisper-medium & 3 s & 0.77 & 0.63 \\
        Whisper-small & 30 s & 0.79 & 0.66 \\
        Whisper-small & 3 s & 0.77 & 0.65 \\
        wav2vec 2.0-large & 30 s & 0.77 & 0.52 \\
        wav2vec 2.0-large & 3 s & 0.57 & 0.19 \\
        \hline
    \end{tabular}
    \label{tab:ablation_encoder}
\end{table}

\subsection{Speech Efficiency Score estimation}
\label{sec:ses_eval}

To test whether frame-level detector output can support a clinical severity
measure, we compute the SES~\cite{amir_speech_2018} for each test recording from
the model predictions and compare it to the SES computed from the reference
labels. SES is a time-domain fluency measure defined as the percentage of fluent
speaking time in the total speaking time:
\begin{equation}
    \mathrm{SES} = 100 \cdot \frac{T_{\mathrm{speech}} -
    T_{\mathrm{dysfluent}}}{T_{\mathrm{speech}}}.
    \label{eq:ses}
\end{equation}
We chose SES because it depends only on dysfluency duration, which frame-level
output provides directly. For each dataset, we use the model with the highest
frame F1-score: the frame-level classifier trained on CASA with 30-second input
windows for the CASA test set (Table~\ref{tab:fully_supervised_results}), and
the frame-level classifier pretrained on CASA and fine-tuned on \KSoFT with
30-second input windows for the \KSoFT test set
(Table~\ref{tab:cross_language_results}). The predicted $T_{\mathrm{dysfluent}}$
is the total duration of positive frames at the 0.5 threshold, and the reference
$T_{\mathrm{dysfluent}}$ is the total duration of labeled dysfluencies.
$T_{\mathrm{speech}}$ is the recording duration excluding the muted interviewer
segments. Pauses are included in $T_{\mathrm{speech}}$ because CASA does not
explicitly label them, so the computed value does not exactly match the
definition by~\cite{amir_speech_2018}, but is rather an approximation.
$T_{\mathrm{speech}}$ is identical for the predicted and reference SES, so any
difference between the two comes from the estimated dysfluent time alone. The
reference labels are the consensus labels for CASA and the single-SLP
annotations for \KSoFT. We report the Pearson correlation coefficient $r$, the
intraclass correlation coefficient for absolute agreement ICC(2,1), their
respective 95\% confidence intervals (CI), the mean absolute error (MAE), and the
mean signed difference (MSD) in SES points.

\begin{figure}[t]
    \centering
    \includegraphics[width=0.75\linewidth]{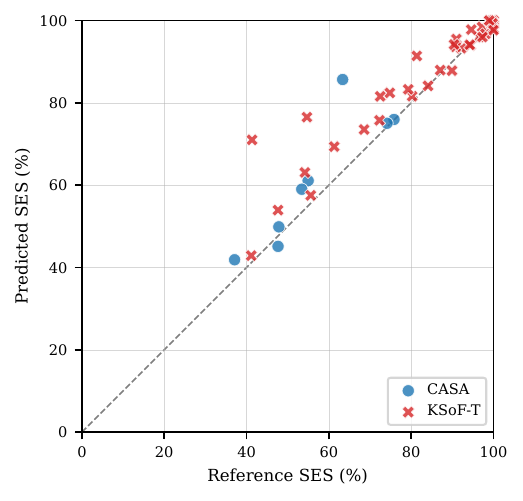}
    \caption{Per-recording Speech Efficiency Score (SES) approximation computed
    from the predictions of the model with the highest frame F1-score against
    SES computed from the reference labels on the CASA (blue dots, 8 recordings)
    and \KSoFT (red crosses, 49 recordings) test sets. The dashed line marks
    perfect agreement.}
    \label{fig:ses_scatter}
\end{figure}

Fig.~\ref{fig:ses_scatter} shows predicted against reference SES for the CASA (8
recordings) and \KSoFT (49 recordings) test sets. On \KSoFT, the predicted SES
agrees closely with the reference ($r$ = 0.957, 95\% CI [0.925, 0.976], ICC =
0.922, 95\% CI [0.843, 0.959], MAE = 3.14 points, MSD = +2.60 points), and on
CASA the agreement is slightly lower, but still good ($r$ = 0.878, 95\% CI
[0.455, 0.978], ICC = 0.834, 95\% CI [0.374, 0.964], MAE = 5.55 points, MSD =
+4.92 points). The correlation coefficients' confidence intervals on CASA are
wide due to the small number of recordings; therefore, the results should be
interpreted with caution. Most recordings lie close to the identity line. The
two outliers in \KSoFT are very noisy recordings, and the one outlier in CASA is
a recording with a large number of long silent blocks, where the model fails to
detect some of the dysfluent frames. On average, the models tend to slightly
overestimate the SES, as indicated by the positive sign of the MSD.

\section{Discussion}
\label{sec:discussion}

\subsection{Weak and mixed supervision}

Timestamped data scarcity is the main challenge in training models for stuttered
speech detection \cite{toyin_aligning_2026}. Weak and mixed supervision may be
used to introduce more readily available clip-level data into the training
process. In our experiments, we found that SEP-28k-E weakly-labeled data can be
used to train a model that generalizes moderately well to strongly-labeled data
in the same language, but does not generalize as well to strongly-labeled data
in a different language. This is likely due to the fact that the distribution of
the \KSoFT dataset is different enough from the SEP-28k-E dataset that the
learned stuttering representations do not transfer effectively. Because the
frame-level output of a model trained only with clip-level labels has no
anchored scale (Section~\ref{sec:minn}), part of this gap may also be due to the
fixed decision threshold being poorly matched to the output distribution on
\KSoFT. Even though the performance of the weakly-supervised models is lower
than that of the fully-supervised models, the weakly-supervised models can still
be used as a useful starting point for languages in which strongly-labeled data
is not available.

Mixed-supervision training can be used to combine both weakly- and
strongly-labeled data to maximize the amount of data available for training. In
our experiments, however, we found that mixed-supervision training worsened
within-corpus performance when compared to fully-supervised training on the CASA
dataset, and no significant improvements were achieved on the \KSoFT dataset.
The most likely explanation for this effect is that the distribution of the
weakly-labeled SEP-28k-E data is too different from the target dataset.
Cross-corpus performance, on the other hand, benefits from the addition of
out-of-domain weakly-labeled data to the training process. Training only on a
limited amount of strongly-labeled data means that the model might receive
insufficient information to be able to generalize to data outside of the
training data domain. The added diversity of the training data likely helps the
model capture better stuttering representations than if only limited frame-level
data were used. This result suggests that, under the 3-second window length
constraint, weakly-labeled data can be useful in mixed-supervision settings if
no strongly-labeled data is available in the target domain, for example in
applying stuttering detection systems to low- and zero-resource languages.

\subsection{Impact of synthetic data pretraining}

Timestamped data scarcity can also be tackled through synthetic stuttering data,
which can be timestamp-annotated without the need for extensive manual labeling
and expert annotators. However, the results of the synthetic pretraining
experiments in Table~\ref{tab:synthetic_results} indicate that, for our models,
training on synthetic stuttered speech data does not provide a benefit over
training on non-synthetic data only. Even though the model is trained on a large
amount (> 100 hours) of strongly-labeled synthetic data, it still underperforms
models trained on smaller amounts of non-synthetic data. Fine-tuning on
non-synthetic data improves the performance of the model, but it still does not
reach the performance of models trained on non-synthetic data only. Cross-corpus
performance is also not improved by the addition of synthetic data to the
training process, unlike with weakly-labeled non-synthetic data. This indicates
that the synthetic data is not representative enough of real stuttered speech to
learn generalizable features. The synthetic dysfluencies were generated with
rule-based approaches, which likely resulted in stuttering patterns that are
not as varied as those found in real stuttered speech. The large amount of data
likely drives the model to adapt to these rules and overfit to synthetic
stuttering patterns. This reasoning is backed by the fact that the model achieved
very high performance on the synthetic development set during training (over
0.95 frame F1). We suspect that the overfitting would be even more pronounced with a
dataset created by inserting dysfluencies in the audio domain, as this would
inevitably introduce audio artifacts that could easily be learned by powerful
ASR encoders. The underwhelming performance of models trained on synthetic data
is an important consideration for future work: data curation efforts should
focus on real stuttered speech, as it is more representative of the target
domain and leads to better performance. If synthetic data is to be used, it
should be generated with more sophisticated methods that better capture the
variability of real stuttered speech, potentially using generative models
trained on real stuttered speech.

\subsection{Cross-language adaptation}

The data scarcity challenge is especially pronounced in low-resource settings,
where strongly-labeled data might not be available. For this reason, our
cross-language experiments tested the ability of our models to adapt to a
low-resource target language and corpus using either strongly- or weakly-labeled
data. The baseline models were trained only on English CASA frame-level data and
compared with models fine-tuned on the same German speech data under different
supervision settings.

If frame-level data is available in the target language, then fully-supervised
fine-tuning can be employed. Fine-tuning of a CASA-trained model on \KSoFT
frame-level data improves the frame F1-score both on 3-second and 30-second
windows. The result obtained with 30-second windows is the best overall result
on the \KSoFT dataset. As \KSoFT is a relatively small dataset, performance on it
benefits from the inclusion of additional CASA frame-level data, even if the
data is in another language. This is especially evident when 3-second windows
are used, where pretraining on CASA increases the frame and event F1-scores by
0.10. This result shows the benefit of combining source-language data with
limited target-language data. Training on limited target-language data alone is
not sufficient to achieve the best performance, but adding more data from a
related high-resource language can help the model improve on the target
language.

If only clip-level data is available in the target language, mixed-supervision
training on cross-language data can be employed. A model pretrained on English
CASA frame-level data and fine-tuned on German KSoF clip-level data achieves
substantial improvements in frame and event F1-scores over the baseline 3-second
CASA-only model. Interestingly, weakly-supervised fine-tuning on KSoF clip-level
data matches the frame F1 performance of fully-supervised fine-tuning.
Fully-supervised pretraining likely encouraged the MIL attention operator to
learn how to segment stuttering events and allowed for effective language
adaptation from weak labels alone. This means that, for short input window
lengths, weakly-labeled data can be a viable alternative in languages where
timestamped labeling is unavailable or too expensive to obtain.

The 30-second CASA-trained model achieves solid zero-shot cross-corpus
performance on \KSoFT (0.69/0.57 frame/event F1), outperforming all of the
models trained on 3-second windows, and only slightly underperforming the
30-second model fine-tuned on \KSoFT (0.73/0.61 frame/event F1). This suggests
that zero-shot transfer with longer input windows might be the best overall
choice for practical applications where timestamped target-language data is not
available.

\subsection{Differences between English and German datasets}

The German KSoF and \KSoFT datasets differ from the English CASA and SEP-28k-E
datasets in several ways in addition to language.  First, the recording setting
differs: KSoF and \KSoFT were recorded in therapy sessions, and recordings made
after the therapy program contain speech modified by fluency shaping techniques,
whereas SEP-28k-E consists of podcast conversations and CASA of interviews and
reading tasks. Second, the annotation protocols differ: CASA was annotated by
three expert SLPs, with aggregated training labels and consensus test labels,
using a fine-grained taxonomy of dysfluency types, while each \KSoFT recording
was annotated by a single expert SLP with a coarser label set. Since frame-level
metrics depend directly on how annotators place event boundaries, differences in
annotation conventions alone can lower cross-corpus scores. The event-level
collar was also derived from CASA annotator disagreement and may not reflect
boundary uncertainty in \KSoFT.

With a single corpus per language, the effects of language and corpus cannot be
separated, and our cross-language experiments should be understood as
cross-language and cross-corpus adaptation. This does not affect our conclusions
about adaptation. Pretraining on a source corpus and fine-tuning on strongly- or
weakly-labeled target data improve performance on the target corpus regardless
of the source of the domain shift, and adapting to a new language in practice
always involves a new corpus. However, our results cannot be used to quantify
how much of the domain shift is due to language. This would require comparably
collected and annotated corpora in several languages.

\subsection{Impact of input window length}

The results of the fully-supervised experiments in Table
\ref{tab:fully_supervised_results} show that models trained with longer input
windows achieve a higher frame F1-score than models trained with shorter input
windows, with the difference being much more pronounced on \KSoFT. This is again
confirmed by the cross-language adaptation experiments in Table
\ref{tab:cross_language_results}, and the ablation experiments in Table
\ref{tab:ablation_encoder} show that this relationship is even more pronounced
when wav2vec 2.0 encoders are used. A possible explanation is that longer
windows give the model more information about the surrounding speech when making frame-level predictions. This is
especially important for detecting long dysfluencies that last longer than the
3-second input window. For example, silent blocks sometimes last longer than 3
seconds, and if the block is broken up into multiple 3-second segments, there
might not be any acoustic evidence in some of these segments to indicate they
are part of a block, leading to false negatives. Additionally, longer input
windows mean the input audio stream is less fragmented, which allows the model
to better capture the long-term temporal structure of stuttering events. Less
fragmentation also means fewer edge effects, which can occur when a dysfluency
is split across two segments and the model is unable to recognize it as a single
event, or when a split fluent word is misclassified as dysfluent. We note that
window length is not the only difference between the two configurations. With a
fixed batch size, the 3-second models perform more optimizer steps per epoch,
while the 30-second models are trained on more labeled frames per batch.
However, the larger optimization budget of the 3-second models would be expected
to favor them, so it is unlikely to explain the observed difference.

For weakly- and mixed-supervision training, the input window length is
constrained by the clip length of the weakly-labeled dataset. The clip length in
clip-level datasets is usually chosen as a trade-off between the amount of
context information and the temporal resolution of clip-level predictions. It is
the temporal resolution of clip-level predictions that often sets the upper
limit for clip length to 3--5 seconds, making mixed-supervision training with
longer input windows impractical. For practical applications, if continuous
recordings with timestamped labels are available, fully-supervised training on
longer input windows is currently the best option to optimize for frame-level
performance.

\subsection{Impact of the encoder choice}

Ablation experiments in Table~\ref{tab:ablation_encoder} show that the
frame-level model architecture is fairly robust to the choice of the pretrained
encoder. The Whisper and wav2vec 2.0 encoder architectures perform similarly
when 30-second input windows are used, but when 3-second input windows are used,
the Whisper encoder performs substantially better. This might be due to the fact
that the Whisper encoder internally pads every input to 30 seconds, which might
help the model attend better to the relevant parts of the input. Whisper's more
diverse pretraining data might also help the model generalize better to unseen
data, especially when the input is short and less context is available.

The results also show that increasing the size of the pretrained encoder does
not substantially improve the model's performance. The Whisper-medium encoder
performs slightly better in frame F1-score than the Whisper-small encoder when
30-second input windows are used, but this comes at the cost of a more
pronounced drop in event F1-score. When 3-second input windows are used, there
is no statistically significant difference between the Whisper-medium and
Whisper-small encoders in frame F1-score. More stuttering data is likely needed
to fully utilize the more complex architecture of the larger Whisper variants.
The Whisper-small encoder is likely sufficient to capture many of the stuttering
patterns in the available data, and the larger Whisper-medium encoder does not
provide much additional benefit.

\subsection{Practical implications of detection metrics}
\label{sec:metric_implications}

The two metrics used in this work relate to different clinical quantities.
Frame-level F1-score reflects how accurately the total duration of stuttering is
captured, which is what duration-based measures such as SES require. Event-level
F1-score reflects whether individual stuttering events are detected as separate
units, which is required for counting stuttering events or identifying the
longest ones, as in \%SS and SSI-4. The two metrics do not always agree. For
example, the Whisper-medium encoder with 30-second windows achieves the highest
frame-level F1-score on CASA, but a considerably lower event-level F1-score than
Whisper-small (Table~\ref{tab:ablation_encoder}). A model can therefore capture
the overall amount of stuttering well while fragmenting single events or merging
neighboring ones, which would bias event counts. This suggests that
duration-based measures are currently closer to being estimated reliably from
frame-level output than count-based ones, and that the post-processing step that
merges and filters predicted events directly affects count-based measures. The
SES evaluation in Section~\ref{sec:ses_eval} supports this: SES computed from
the best models' output closely matched SES computed from the reference labels
on \KSoFT, and the result on CASA is encouraging but inconclusive due to the small
sample size. Count-based measures were not evaluated: \%SS requires a count of
spoken syllables, which our models do not provide, and the full SSI-4 includes
physical concomitants that cannot be observed in audio. The reference SES is
derived from the same annotations used to evaluate detection, not from
independent clinical severity ratings. This evaluation therefore supports, but
does not replace, clinical validation.

\subsection{Limitations and future work}

The main limitation of this work is the mismatch between the dysfluency classes
of different datasets used for training and evaluation, making multi-class or
multi-label classification challenging. Some datasets use a more granular class
division with blocks, prolongations, and multiple types of repetitions, while
others group most dysfluency types in a single class. Some of the datasets
consider interjections as dysfluencies, while others do not. This mismatch makes
it difficult to compare multi-class results across datasets and to evaluate the
generalization of models trained on one dataset to another. Therefore, we
limited the study to the least common denominator of dysfluency types, which is
the binary classification of fluent and dysfluent speech. For clinical
applications, it would be beneficial to have a more granular classification of
dysfluency types, allowing for more detailed assessments.

The methods in this work are not benchmarked against prior state-of-the-art
methods for frame-level stuttering detection, namely StutterCut
\cite{ghosh_stuttercut_2025a} and YOLO-Stutter~\cite{zhou_yolostutter_2024}.
This is due to a fundamental difference in the frame-level detection paradigm --
the goal of prior methods is to determine the dysfluency boundaries in speech
samples that are already known to contain dysfluencies, while our models are
designed to detect dysfluencies in full speech recordings, which contain both
fluent and dysfluent segments. This makes a direct comparison of the methods
difficult, as the evaluation methods and metrics used in prior works are not
suitable for our task. Other frame-level methods~\cite{harvill_framelevel_2022,
shih_selfsupervised_2024} use proprietary synthetic data for model pretraining,
as well as proprietary datasets for evaluation, limiting their reproducibility
and making a direct comparison impossible.

Another limitation lies in the languages studied in the cross-language adaptation
experiments. Due to data availability, we only considered English and German,
both belonging to the Germanic language family. It is unclear how well the
models would adapt to languages from other language families. Future work should
explore cross-language adaptation to languages from different language families,
including those with different phonetic and prosodic characteristics, such as
tonal languages or languages with different syllable structures. This line of
research depends heavily on the availability of suitable frame-level datasets in
the target languages, a challenge that is not easy to overcome. Cooperation with
clinical experts and the PWS community is necessary to collect more diverse data
with high-quality labels, especially in low-resource languages.

Finally, our conclusions are drawn from two timestamped corpora of a few hours
each. The relative ranking of strategies may change as more timestamped data
becomes available. For example, the benefit of weak or cross-language data is
likely to shrink as the amount of in-domain timestamped data grows. A
learning-curve analysis, varying the amount of timestamped and weakly-labeled
data, would show where these crossover points lie. This was not feasible with
the current corpora, as subsampling the small training sets would leave too few
speakers for reliable estimates. Our recommendations should therefore be read as
applying to the low-resource regime studied here.

\section{Conclusion}
\label{sec:conclusion}

In this work, we compared fully-supervised, weakly-supervised, and
mixed-supervision methods using two frame-level stuttering detection model
architectures. We evaluated the training methods on two datasets, CASA and
\KSoFT, and explored the impact of input window length and pretrained encoder
choice. We also investigated the use of synthetic data for pretraining.
Finally, cross-language adaptation to low-resource languages with varying
degrees of supervision was studied. 

To answer \textbf{RQ1}, the experimental results show that fully-supervised
training on longer input windows achieves the best overall performance, but
mixed-supervision training can improve cross-dataset generalization on
equal-length input windows, especially when only limited frame-level data is
available. In response to \textbf{RQ2}, pretraining on large amounts of
rule-based synthetic data does not improve performance over training on smaller
amounts of non-synthetic data. Regarding \textbf{RQ3}, cross-language adaptation
experiments show that, if strongly-labeled target language data is available,
fine-tuning high-resource language models on this data leads to the best target
language performance. Mixed-supervision fine-tuning on clip-level data can also
be effective for cross-language adaptation under equal input window lengths when
frame-level labels are not available. However, the best overall performance on
German data without timestamped target-language data was achieved by zero-shot
evaluation of the English-trained model with longer input windows.

Following these results, we conclude that the choice of training method and
model architecture should be guided by the availability of labeled data and the
specific application requirements. Future data collection efforts should focus
on obtaining more diverse and representative datasets. Obtaining frame-level or
timestamped labels in collaboration with clinical experts should be the main
focus, as they proved the most useful for training frame-level stuttering
detection models. However, in cases where frame-level labels cannot be obtained
due to time or cost constraints, weakly-labeled data can still be used to
improve performance in low-resource languages under equal input window lengths.

In a clinical context, frame-level stuttering detection models could provide the
duration and frequency of dysfluencies required by existing assessment
protocols. We showed that the Speech Efficiency Score derived from model output
closely matches the score derived from expert annotations on German data.
Count-based measures such as \%SS and SSI-4 were not evaluated, and agreement
with independent clinical severity ratings remains to be established. Additional
work is needed to improve the event-level performance of the models and
generalization to other languages, as this is necessary for the wide adoption of
automated dysfluency assessment. More diverse frame-level datasets could help
support this goal. Clinical validation of the models is also necessary to ensure
that they are reliable and effective in real-world clinical settings.

\section*{Acknowledgment}

Computing resources used in this research were provided by the University of
Zagreb Computing Centre (SRCE).

Generative AI tools (Claude by Anthropic) were used to generate parts of the
code used in the experiments and to assist with the language editing of the
manuscript. The authors reviewed and edited the content as needed and take full
responsibility for the final version of the manuscript.

\bibliographystyle{IEEEtran}
\bibliography{bibliography}

@inproceedings{ameer_lmswhisper_2026,
  title = {{{LMS-Whisper}}: {{Efficient Lightweight Whisper}} for {{Multi-Stutter Speech Classification}}},
  shorttitle = {{{LMS-Whisper}}},
  booktitle = {{{ICASSP}} 2026 - 2026 {{IEEE Int}}. {{Conf}}. {{Acoust}}. {{Speech Signal Process}}. {{ICASSP}}},
  author = {Ameer, Huma and Fatima, Mehwish and Latif, Rabia and Latif, Seemab},
  year = 2026,
  month = may,
  pages = {19267--19271},
  issn = {2379-190X},
  doi = {10.1109/ICASSP55912.2026.11463681},
  urldate = {2026-05-11}
}

@article{ameer_whisper_2026,
  title = {Whisper in {{Focus}}: {{Parameter-Efficient Stuttering Disfluency Classification}}},
  shorttitle = {Whisper in {{Focus}}},
  author = {Ameer, Huma and Fatima, Mehwish and Othman, Esam Mohammed Asem and Mukhtar, Sana and Jamail, Nor Shahida Mohd and Latif, Rabia and Latif, Seemab},
  year = 2026,
  journal = {IEEE Access},
  volume = {14},
  pages = {74412--74425},
  issn = {2169-3536},
  doi = {10.1109/ACCESS.2026.3693115},
  urldate = {2026-07-15}
}

@article{amir_speech_2018,
  title = {The {{Speech Efficiency Score}} ({{SES}}): {{A}} Time-Domain Measure of Speech Fluency},
  shorttitle = {The {{Speech Efficiency Score}} ({{SES}})},
  author = {Amir, Ofer and Shapira, Yair and Mick, Liron and Yaruss, J. Scott},
  year = 2018,
  month = dec,
  journal = {J. Fluen. Disord.},
  volume = {58},
  pages = {61--69},
  issn = {0094-730X},
  doi = {10.1016/j.jfludis.2018.08.001},
  urldate = {2025-11-19}
}

@inproceedings{baevski_wav2vec_2020a,
  title = {Wav2vec 2.0: {{A Framework}} for {{Self-Supervised Learning}} of {{Speech Representations}}},
  shorttitle = {Wav2vec 2.0},
  booktitle = {Adv. {{Neural Inf}}. {{Process}}. {{Syst}}.},
  author = {Baevski, Alexei and Zhou, Yuhao and Mohamed, Abdelrahman and Auli, Michael},
  year = 2020,
  volume = {33},
  pages = {12449--12460},
  publisher = {Curran Associates, Inc.},
  urldate = {2026-01-12}
}

@inproceedings{batra_boli_2025,
  title = {Boli: {{A}} Dataset for Understanding Stuttering Experience and Analyzing Stuttered Speech},
  shorttitle = {Boli},
  booktitle = {{{IEEE Int}}. {{Conf}}. {{Acoust}}. {{Speech Signal Process}}. {{ICASSP}}},
  author = {Batra, Ashita and Narang, Mannas and Sharma, Neeraj Kumar and Das, Pradip K.},
  year = 2025,
  month = apr,
  pages = {1--4},
  issn = {2379-190X},
  doi = {10.1109/ICASSP49660.2025.10888349},
  urldate = {2025-11-17}
}

@inproceedings{batra_exploring_2025,
  title = {Exploring {{Whisper Embeddings}} for {{Stutter Detection}}: {{A Layer-Wise Study}}},
  shorttitle = {Exploring {{Whisper Embeddings}} for {{Stutter Detection}}},
  booktitle = {2025 33rd {{Eur}}. {{Signal Process}}. {{Conf}}. {{EUSIPCO}}},
  author = {Batra, Ashita and Kar, Brajesh and Das, Pradip K},
  year = 2025,
  month = sep,
  pages = {61--65},
  doi = {10.23919/EUSIPCO63237.2025.11226086},
  urldate = {2026-07-15}
}

@inproceedings{bayerl_automated_2020,
  title = {Towards {{Automated Assessment}} of {{Stuttering}} and {{Stuttering Therapy}}},
  booktitle = {Text {{Speech Dialogue}}},
  author = {Bayerl, Sebastian P. and H{\"o}nig, Florian and Reister, Jo{\"e}lle and Riedhammer, Korbinian},
  year = 2020,
  pages = {386--396},
  publisher = {Springer International Publishing},
  doi = {10.1007/978-3-030-58323-1_42},
  isbn = {978-3-030-58323-1},
  langid = {english}
}

@article{bayerl_classification_2023,
  title = {Classification of Stuttering -- {{The ComParE}} Challenge and Beyond},
  author = {Bayerl, Sebastian P. and Gerczuk, Maurice and Batliner, Anton and Bergler, Christian and Amiriparian, Shahin and Schuller, Bj{\"o}rn and N{\"o}th, Elmar and Riedhammer, Korbinian},
  year = 2023,
  month = jun,
  journal = {Computer Speech \& Language},
  volume = {81},
  pages = {101519},
  issn = {0885-2308},
  doi = {10.1016/j.csl.2023.101519},
  urldate = {2025-11-20}
}

@inproceedings{bayerl_detecting_2022,
  title = {Detecting {{Dysfluencies}} in {{Stuttering Therapy Using}} Wav2vec 2.0},
  booktitle = {Interspeech 2022},
  author = {Bayerl, Sebastian Peter and Wagner, Dominik and Noeth, Elmar and Riedhammer, Korbinian},
  year = 2022,
  month = sep,
  pages = {2868--2872},
  publisher = {ISCA},
  doi = {10.21437/interspeech.2022-10908},
  urldate = {2025-07-11},
  langid = {english}
}

@inproceedings{bayerl_influence_2022,
  title = {The {{Influence}} of~{{Dataset Partitioning}} on~{{Dysfluency Detection Systems}}},
  booktitle = {Text {{Speech Dialogue}}},
  author = {Bayerl, Sebastian P. and Wagner, Dominik and N{\"o}th, Elmar and Bocklet, Tobias and Riedhammer, Korbinian},
  year = 2022,
  pages = {423--436},
  publisher = {Springer International Publishing},
  doi = {10.1007/978-3-031-16270-1_35},
  isbn = {978-3-031-16270-1},
  langid = {english}
}

@inproceedings{bayerl_ksof_2022a,
  title = {{{KSoF}}: {{The Kassel State}} of {{Fluency Dataset}} -- {{A Therapy Centered Dataset}} of {{Stuttering}}},
  shorttitle = {{{KSoF}}},
  booktitle = {Proc. {{Thirteen}}. {{Lang}}. {{Resour}}. {{Eval}}. {{Conf}}.},
  author = {Bayerl, Sebastian and {Wolff von Gudenberg}, Alexander and H{\"o}nig, Florian and Noeth, Elmar and Riedhammer, Korbinian},
  year = 2022,
  month = jun,
  pages = {1780--1787},
  publisher = {European Language Resources Association},
  urldate = {2026-01-08}
}

@inproceedings{bayerl_stutter_2023a,
  title = {A {{Stutter Seldom Comes Alone}} -- {{Cross-Corpus Stuttering Detection}} as a {{Multi}}-Label {{Problem}}},
  booktitle = {Interspeech 2023},
  author = {Bayerl, Sebastian P. and Wagner, Dominik and Baumann, Ilja and H{\"o}nig, Florian and Bocklet, Tobias and N{\"o}th, Elmar and Riedhammer, Korbinian},
  year = 2023,
  pages = {1538--1542},
  doi = {10.21437/Interspeech.2023-2026},
  urldate = {2026-01-08}
}

@article{bernsteinratner_fluency_2018a,
  title = {Fluency {{Bank}}: {{A}} New Resource for Fluency Research and Practice},
  shorttitle = {Fluency {{Bank}}},
  author = {Bernstein Ratner, Nan and MacWhinney, Brian},
  year = 2018,
  month = jun,
  journal = {Journal of Fluency Disorders},
  volume = {56},
  pages = {69--80},
  issn = {0094-730X},
  doi = {10.1016/j.jfludis.2018.03.002},
  urldate = {2025-09-23}
}

@inproceedings{changawala_whister_2024,
  title = {Whister: {{Using Whisper}}'s Representations for {{Stuttering}} Detection},
  shorttitle = {Whister},
  booktitle = {Interspeech 2024},
  author = {Changawala, Vrushank and Rudzicz, Frank},
  year = 2024,
  month = sep,
  pages = {897--901},
  publisher = {ISCA},
  doi = {10.21437/interspeech.2024-2293},
  urldate = {2025-07-11},
  langid = {english}
}

@inproceedings{ghosh_stuttercut_2025a,
  title = {{{StutterCut}}: {{Uncertainty-Guided Normalised Cut}} for {{Dysfluency Segmentation}}},
  shorttitle = {{{StutterCut}}},
  booktitle = {Interspeech 2025},
  author = {Ghosh, Suhita and Jouaiti, Melanie and Perschewski, Jan-Ole and Stober, Sebastian},
  year = 2025,
  month = aug,
  pages = {808--812},
  publisher = {ISCA},
  doi = {10.21437/Interspeech.2025-151},
  urldate = {2025-12-08},
  langid = {english}
}

@inproceedings{gong_as70_2024a,
  title = {{{AS-70}}: {{A Mandarin}} Stuttered Speech Dataset for Automatic Speech Recognition and Stuttering Event Detection},
  shorttitle = {{{AS-70}}},
  booktitle = {{{INTERSPEECH}} 2024},
  author = {Gong, Rong and Xue, Hongfei and Wang, Lezhi and Xu, Xin and Li, Qisheng and Xie, Lei and Bu, Hui and Wu, Shaomei and Zhou, Jiaming and Qin, Yong and Zhang, Binbin and Du, Jun and Bin, Jia and Li, Ming},
  year = 2024,
  pages = {5098--5102},
  publisher = {Isca-Int Speech Communication Assoc},
  issn = {2308-457X},
  doi = {10.21437/Interspeech.2024-918},
  langid = {english}
}

@incollection{haas_multilingual_2026,
  title = {Multilingual {{Stutter Event Detection}} for {{English}}, {{German}}, and {{Mandarin Speech}}},
  booktitle = {Text, {{Speech}}, and {{Dialogue}}},
  author = {Haas, Felix and Bayerl, Sebastian P.},
  year = 2026,
  volume = {16029},
  pages = {194--206},
  publisher = {Springer Nature Switzerland},
  doi = {10.1007/978-3-032-02548-7_17},
  urldate = {2026-02-16},
  isbn = {978-3-032-02547-0 978-3-032-02548-7},
  langid = {english}
}

@inproceedings{harvill_framelevel_2022,
  title = {Frame-{{Level Stutter Detection}}},
  booktitle = {Interspeech 2022},
  author = {Harvill, John and {Hasegawa-Johnson}, Mark and Yoo, Chang D.},
  year = 2022,
  month = sep,
  pages = {2843--2847},
  publisher = {ISCA},
  doi = {10.21437/Interspeech.2022-204},
  urldate = {2025-12-01},
  langid = {english}
}

@article{howell_university_2009,
  title = {The {{University College London Archive}} of {{Stuttered Speech}} ({{UCLASS}})},
  author = {Howell, Peter and Davis, Stephen and Bartrip, Jon},
  year = 2009,
  month = apr,
  journal = {J. Speech Lang. Hear. Res.},
  volume = {52},
  number = {2},
  pages = {556--569},
  publisher = {American Speech-Language-Hearing Association},
  doi = {10.1044/1092-4388(2009/07-0129)},
  urldate = {2026-07-07}
}

@inproceedings{ilse_attentionbased_2018,
  title = {Attention-Based {{Deep Multiple Instance Learning}}},
  booktitle = {Proc. 35th {{Int}}. {{Conf}}. {{Mach}}. {{Learn}}.},
  author = {Ilse, Maximilian and Tomczak, Jakub and Welling, Max},
  year = 2018,
  month = jul,
  pages = {2127--2136},
  publisher = {PMLR},
  issn = {2640-3498},
  urldate = {2026-01-08},
  langid = {english}
}

@inproceedings{jiang_fgcl_2024,
  title = {{{FGCL}}: {{Fine-Grained Contrastive Learning For Mandarin Stuttering Event Detection}}},
  shorttitle = {{{FGCL}}},
  booktitle = {2024 {{IEEE Spok}}. {{Lang}}. {{Technol}}. {{Workshop SLT}}},
  author = {Jiang, Han and Wang, Wenyu and Zhou, Yiquan and Ding, Hongwu and Xu, Jiacheng and Zhu, Jihua},
  year = 2024,
  month = dec,
  pages = {379--384},
  doi = {10.1109/SLT61566.2024.10832216},
  urldate = {2026-11-19}
}

@inproceedings{khanna_multiview_2026,
  title = {Multi-{{View Hierarchical Hypergraph Neural Network}} for {{Automatic Stuttering Detection}}},
  booktitle = {{{ICASSP}} 2026 - 2026 {{IEEE Int}}. {{Conf}}. {{Acoust}}. {{Speech Signal Process}}. {{ICASSP}}},
  author = {Khanna, Pragya and Vuppala, Anil Kumar},
  year = 2026,
  month = may,
  pages = {14947--14951},
  issn = {2379-190X},
  doi = {10.1109/ICASSP55912.2026.11460488},
  urldate = {2026-05-11}
}

@inproceedings{khanna_stud_2025,
  title = {{{StuD}}: {{A Multimodal Approach}} for {{Stuttering Detection}} with {{RAG}} and {{Fusion Strategies}}},
  shorttitle = {{{StuD}}},
  booktitle = {Proc. 14th {{Int}}. {{Jt}}. {{Conf}}. {{Nat}}. {{Lang}}. {{Process}}. 4th {{Conf}}. {{Asia-Pac}}. {{Chapter Assoc}}. {{Comput}}. {{Linguist}}.},
  author = {Khanna, Pragya and Kommagouni, Priyanka and Narasinga, Vamshi Raghu Simha and Vuppala, Anil},
  year = 2025,
  month = dec,
  pages = {698--707},
  publisher = {{The Asian Federation of Natural Language Processing and The Association for Computational Linguistics}},
  doi = {10.18653/v1/2025.ijcnlp-long.39},
  urldate = {2026-05-15},
  isbn = {979-8-89176-298-5}
}

@article{kourkounakis_fluentnet_2021a,
  title = {{{FluentNet}}: {{End}}-to-{{End Detection}} of {{Stuttered Speech Disfluencies With Deep Learning}}},
  shorttitle = {{{FluentNet}}},
  author = {Kourkounakis, Tedd and Hajavi, Amirhossein and Etemad, Ali},
  year = 2021,
  journal = {IEEEACM Trans. Audio Speech Lang. Process.},
  volume = {29},
  pages = {2986--2999},
  issn = {2329-9304},
  doi = {10.1109/TASLP.2021.3110146},
  urldate = {2025-07-11}
}

@article{kunsch_jackknife_1989,
  title = {The {{Jackknife}} and the {{Bootstrap}} for {{General Stationary Observations}}},
  author = {K{\"u}nsch, Hans R.},
  year = 1989,
  journal = {Ann. Stat.},
  volume = {17},
  number = {3},
  eprint = {2241719},
  eprinttype = {jstor},
  pages = {1217--1241},
  publisher = {Institute of Mathematical Statistics},
  issn = {0090-5364},
  urldate = {2026-11-19}
}

@inproceedings{lea_sep28k_2021,
  title = {{{SEP-28}}k: {{A Dataset}} for {{Stuttering Event Detection}} from {{Podcasts}} with {{People Who Stutter}}},
  shorttitle = {{{SEP-28}}k},
  booktitle = {{{IEEE Int}}. {{Conf}}. {{Acoust}}. {{Speech Signal Process}}. {{ICASSP}}},
  author = {Lea, Colin and Mitra, Vikramjit and Joshi, Aparna and Kajarekar, Sachin and Bigham, Jeffrey P.},
  year = 2021,
  month = jun,
  pages = {6798--6802},
  issn = {2379-190X},
  doi = {10.1109/ICASSP39728.2021.9413520},
  urldate = {2025-11-17}
}

@inproceedings{liyanarachchi_paediatrichgnn_2026b,
  title = {Paediatric-{{HGNN}}: {{A Hybrid Heterogeneous Graph Neural Network}} for {{Detecting Disfluency}} in {{Children}}'s {{Speech}} via {{Multiscale Acoustic Fusion}}},
  shorttitle = {Paediatric-{{HGNN}}},
  booktitle = {Interspeech 2026},
  author = {Liyanarachchi, Rashini and Mackay, Rachael and Short, Alison and Joshi, Aditya and Meijering, Erik},
  year = 2026,
  month = sep,
  pages = {5600--5604},
  publisher = {ISCA},
  doi = {10.21437/Interspeech.2026-1131},
  urldate = {2026-11-19},
  langid = {english}
}

@article{mesaros_metrics_2016,
  title = {Metrics for {{Polyphonic Sound Event Detection}}},
  author = {Mesaros, Annamaria and Heittola, Toni and Virtanen, Tuomas},
  year = 2016,
  month = jun,
  journal = {Appl. Sci.},
  volume = {6},
  number = {6},
  pages = {162},
  publisher = {Multidisciplinary Digital Publishing Institute},
  issn = {2076-3417},
  doi = {10.3390/app6060162},
  urldate = {2026-07-10},
  copyright = {http://creativecommons.org/licenses/by/3.0/},
  langid = {english}
}

@inproceedings{miyahara_stuttering_2025,
  title = {Stuttering {{Detection Based}} on {{Self-Attention Weights}} of {{Temporal Acoustic Vector Sequence}}},
  booktitle = {Interspeech 2025},
  author = {Miyahara, Genzo and Kato, Tsuneo and Tamura, Akihiro},
  year = 2025,
  month = aug,
  pages = {5298--5302},
  publisher = {ISCA},
  doi = {10.21437/Interspeech.2025-1124},
  urldate = {2026-01-08},
  langid = {english}
}

@inproceedings{narasingaEnhancingStutteringDetection2024,
  title = {Enhancing {{Stuttering Detection}}: {{A Syllable-Level Stutter Dataset}}},
  shorttitle = {Enhancing {{Stuttering Detection}}},
  booktitle = {2024 {{Int}}. {{Conf}}. {{Signal Process}}. {{Commun}}. {{SPCOM}}},
  author = {Narasinga, Vamshiraghusimha and Fathima, Hina and Motepalli, Kowshik Sai and Mahesh, Sangeetha and C, Sai Akarsh and Barche, Purva and Mirishkar, Sai Ganesh and Abraham, Ajish K and Vuppala, Anil},
  year = 2024,
  month = jul,
  pages = {1--5},
  issn = {2474-915X},
  doi = {10.1109/SPCOM60851.2024.10631644},
  urldate = {2025-07-11}
}

@inproceedings{radford_robust_2023,
  title = {Robust {{Speech Recognition}} via {{Large-Scale Weak Supervision}}},
  booktitle = {Proc. 40th {{Int}}. {{Conf}}. {{Mach}}. {{Learn}}.},
  author = {Radford, Alec and Kim, Jong Wook and Xu, Tao and Brockman, Greg and Mcleavey, Christine and Sutskever, Ilya},
  year = 2023,
  month = jul,
  pages = {28492--28518},
  publisher = {PMLR},
  issn = {2640-3498},
  urldate = {2026-01-12},
  langid = {english}
}

@article{riley_stuttering_1972,
  title = {A {{Stuttering Severity Instrument}} for {{Children}} and {{Adults}}},
  author = {Riley, Glyndon D.},
  year = 1972,
  month = aug,
  journal = {J. Speech Hear. Disord.},
  volume = {37},
  number = {3},
  pages = {314--322},
  publisher = {American Speech-Language-Hearing Association},
  doi = {10.1044/jshd.3703.314},
  urldate = {2025-11-19}
}

@article{sheikh_advancing_2023,
  title = {Advancing {{Stuttering Detection}} via {{Data Augmentation}}, {{Class-Balanced Loss}} and {{Multi-Contextual Deep Learning}}},
  author = {Sheikh, Shakeel A. and Sahidullah, Md and Hirsch, Fabrice and Ouni, Slim},
  year = 2023,
  month = may,
  journal = {IEEE J. Biomed. Health Inform.},
  volume = {27},
  number = {5},
  pages = {2553--2564},
  issn = {2168-2208},
  doi = {10.1109/JBHI.2023.3248281},
  urldate = {2025-07-11}
}

@inproceedings{sheikh_stutternet_2021,
  title = {{{StutterNet}}: {{Stuttering Detection Using Time Delay Neural Network}}},
  shorttitle = {{{StutterNet}}},
  booktitle = {2021 29th {{Eur}}. {{Signal Process}}. {{Conf}}. {{EUSIPCO}}},
  author = {Sheikh, Shakeel A. and Sahidullah, Md and Hirsch, Fabrice and Ouni, Slim},
  year = 2021,
  month = aug,
  pages = {426--430},
  issn = {2076-1465},
  doi = {10.23919/EUSIPCO54536.2021.9616063},
  urldate = {2025-07-15}
}

@inproceedings{shih_selfsupervised_2024,
  title = {Self-{{Supervised Speech Models For Word-Level Stuttered Speech Detection}}},
  booktitle = {{{IEEE Spok}}. {{Lang}}. {{Technol}}. {{Workshop SLT}}},
  author = {Shih, Yi-Jen and Gkalitsiou, Zoi and Dimakis, Alexandros G. and Harwath, David},
  year = 2024,
  pages = {937--944},
  publisher = {IEEE},
  issn = {2639-5479},
  doi = {10.1109/SLT61566.2024.10832220},
  isbn = {979-8-3503-9226-5 979-8-3503-9225-8},
  langid = {english}
}

@inproceedings{susac_stuttering_2026,
  title = {Stuttering {{Classification}} and {{Segmentation}} with {{Attention-Based Multiple Instance Learning}}},
  booktitle = {Proc. {{Interspeech}} 2026},
  author = {Su{\v s}ac, Petar and Bayerl, Sebastian P. and D{\v z}apo, Hrvoje},
  year = 2026,
  pages = {2024--2029},
  doi = {10.21437/Interspeech.2026-1091},
  urldate = {2026-11-16},
  langid = {english}
}

@inproceedings{toyin_aligning_2026,
  title = {Aligning {{Stuttered-Speech Research}} with {{End-User Needs}}: {{Scoping Review}}, {{Survey}}, and {{Guidelines}}},
  shorttitle = {Aligning {{Stuttered-Speech Research}} with {{End-User Needs}}},
  booktitle = {Proc. {{Interspeech}} 2026},
  author = {Toyin, Hawau Olamide and Apampa, Mutiah and Aremu, Toluwani and Alblooshi, Humaid and Valente, Ana Rita and Leal, Gon{\c c}alo and Yue, Zhengjun and Talat, Zeerak and Aldarmaki, Hanan},
  year = 2026,
  pages = {4344--4353},
  doi = {10.21437/Interspeech.2026-1704},
  urldate = {2026-11-16},
  langid = {english}
}

@inproceedings{turpault_sound_2019,
  title = {Sound Event Detection in Domestic Environments with Weakly Labeled Data and Soundscape Synthesis},
  booktitle = {Workshop {{Detect}}. {{Classif}}. {{Acoust}}. {{Scenes Events}}},
  author = {Turpault, Nicolas and Serizel, Romain and Parag Shah, Ankit and Salamon, Justin},
  year = 2019,
  month = oct,
  urldate = {2026-11-19}
}

@inproceedings{valente_clinical_2025,
  title = {Clinical {{Annotations}} for {{Automatic Stuttering Severity Assessment}}},
  booktitle = {Interspeech 2025},
  author = {Valente, Ana and Marew, Rufael and Toyin, Hawau and {Al-Ali}, Hamdan and Bohnen, Anelise and Becerra, Inma and Soares, Elsa and Leal, Gon{\c c}alo and Aldarmaki, Hanan},
  year = 2025,
  month = aug,
  pages = {4318--4322},
  publisher = {ISCA},
  doi = {10.21437/Interspeech.2025-1916},
  urldate = {2026-01-28},
  langid = {english}
}

@inproceedings{wagner_large_2024,
  title = {Large {{Language Models}} for {{Dysfluency Detection}} in {{Stuttered Speech}}},
  booktitle = {Interspeech 2024},
  author = {Wagner, Dominik and Bayerl, Sebastian P. and Baumann, Ilja and Noeth, Elmar and Riedhammer, Korbinian and Bocklet, Tobias},
  year = 2024,
  month = sep,
  pages = {5118--5122},
  publisher = {ISCA},
  doi = {10.21437/Interspeech.2024-2120},
  urldate = {2026-07-07},
  langid = {english}
}

@article{wang_revisiting_2018,
  title = {Revisiting Multiple Instance Neural Networks},
  author = {Wang, Xinggang and Yan, Yongluan and Tang, Peng and Bai, Xiang and Liu, Wenyu},
  year = 2018,
  month = feb,
  journal = {Pattern Recognition},
  volume = {74},
  pages = {15--24},
  issn = {0031-3203},
  doi = {10.1016/j.patcog.2017.08.026},
  urldate = {2026-01-08}
}

@inproceedings{xue_findings_2024a,
  title = {Findings of the 2024 {{Mandarin Stuttering Event Detection}} and {{Automatic Speech Recognition Challenge}}},
  booktitle = {2024 {{IEEE Spok}}. {{Lang}}. {{Technol}}. {{Workshop SLT}}},
  author = {Xue, Hongfei and Gong, Rong and Shao, Mingchen and Xu, Xin and Wang, Lezhi and Xie, Lei and Bu, Hui and Zhou, Jiaming and Qin, Yong and Du, Jun and Li, Ming and Zhang, Binbin and Jia, Bin},
  year = 2024,
  month = dec,
  pages = {385--392},
  doi = {10.1109/SLT61566.2024.10832208},
  urldate = {2026-07-20}
}

@inproceedings{zhang_analysis_2025,
  title = {Analysis and {{Evaluation}} of {{Synthetic Data Generation}} in {{Speech Dysfluency Detection}}},
  booktitle = {Interspeech 2025},
  author = {Zhang, Jinming and Zhou, Xuanru and Lian, Jiachen and Li, Shuhe and Li, William and Ezzes, Zoe and Bogley, Rian and Wauters, Lisa and Miller, Zachary and Vonk, Jet and Morin, Brittany and {Gorno-Tempini}, Maria and Anumanchipalli, Gopala},
  year = 2025,
  month = aug,
  pages = {1853--1857},
  publisher = {ISCA},
  doi = {10.21437/Interspeech.2025-2658},
  urldate = {2026-01-28},
  langid = {english}
}

@inproceedings{zhou_yolostutter_2024,
  title = {{{YOLO-Stutter}}: {{End}}-to-End {{Region-Wise Speech Dysfluency Detection}}},
  shorttitle = {{{YOLO-Stutter}}},
  booktitle = {Interspeech 2024},
  author = {Zhou, Xuanru and Kashyap, Anshul and Li, Steve and Sharma, Ayati and Morin, Brittany and Baquirin, David and Vonk, Jet and Ezzes, Zoe and Miller, Zachary and Tempini, Maria and Lian, Jiachen and Anumanchipalli, Gopala},
  year = 2024,
  month = sep,
  pages = {937--941},
  publisher = {ISCA},
  doi = {10.21437/Interspeech.2024-1855},
  urldate = {2025-10-29},
  langid = {english}
}

\begin{IEEEbiography}[{\includegraphics[width=1in,height=1.25in,clip,keepaspectratio]{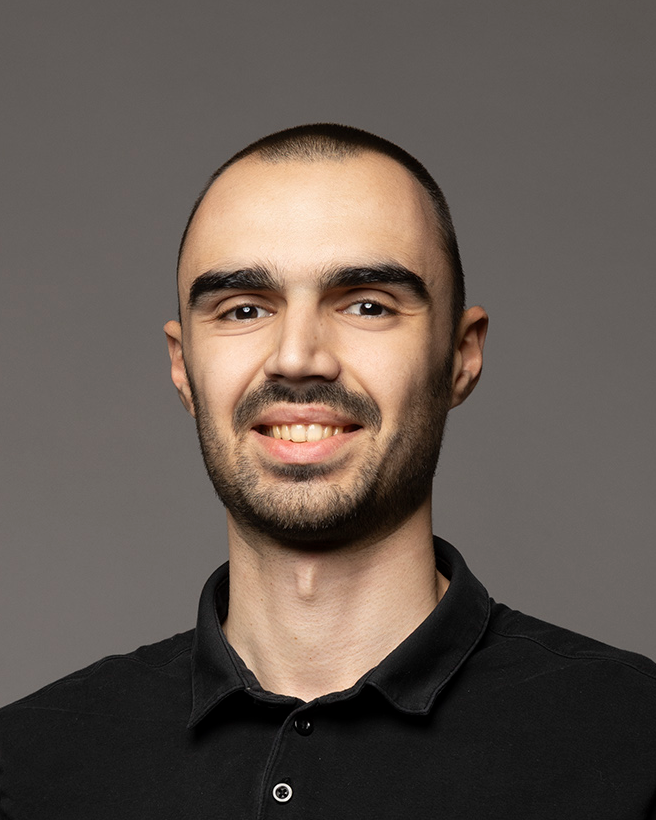}}]{Petar
Su\v{s}ac} (Graduate Student Member, IEEE) received the B.Sc. and M.Sc. degrees
in computer engineering from the University of Zagreb, Faculty of Electrical
Engineering and Computing (FER), Zagreb, Croatia, in 2022 and 2024,
respectively. He is currently employed as a Researcher with the Department of
Electronic Systems and Information Processing at FER, and is pursuing the Ph.D.
degree in computer science. His professional and research interests include
pathological speech processing, edge AI, biomedical signal processing, and
embedded systems. He is a person who stutters, an active member of local
stuttering support groups, and a promoter of stuttering awareness.
\end{IEEEbiography}

\begin{IEEEbiography}[{\includegraphics[width=1in,height=1.25in,clip,keepaspectratio]{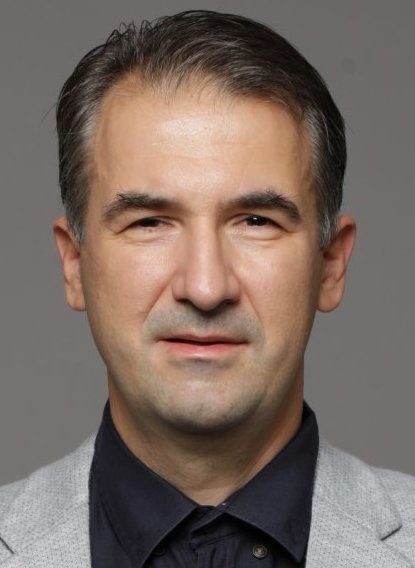}}]{Hrvoje
D\v{z}apo} (Senior Member, IEEE) received the Dipl.-Ing. degree and the Ph.D.
degree in electrical engineering from the University of Zagreb, Faculty of
Electrical Engineering and Computing (FER), Zagreb, Croatia, in 1999 and 2007,
respectively. Since 1999, he has been with the Faculty of Electrical Engineering
and Computing, University of Zagreb, where he held the positions of Research and
Teaching Assistant, Senior Assistant, Assistant Professor, and Associate
Professor. Since 2022, he has been a Full Professor. He has led and participated
in numerous national and international research and development projects and is
a co-inventor on a granted European patent. His research interests include
instrumentation and measurement, embedded and real-time computer systems,
biomedical instrumentation, wireless sensor systems, and the application of
signal processing and machine learning to biomedical signals. Dr. Džapo was a
recipient of the IEEE Croatia Section Award for Exceptional Contribution to
Engineering Education in 2019. He has served as the Chair of the IEEE
Instrumentation and Measurement Society (IMS) Croatia Chapter and the Vice-Chair
of the IEEE Engineering in Medicine and Biology Society (EMBS) Croatia Chapter.
He is also a member of the International Federation for Medical and Biological
Engineering (IFMBE). Since 2025, he has been a member of the Croatian Academy of
Engineering (HATZ).
\end{IEEEbiography}

\begin{IEEEbiography}
[{\includegraphics[width=1in,height=1.25in,clip,keepaspectratio]{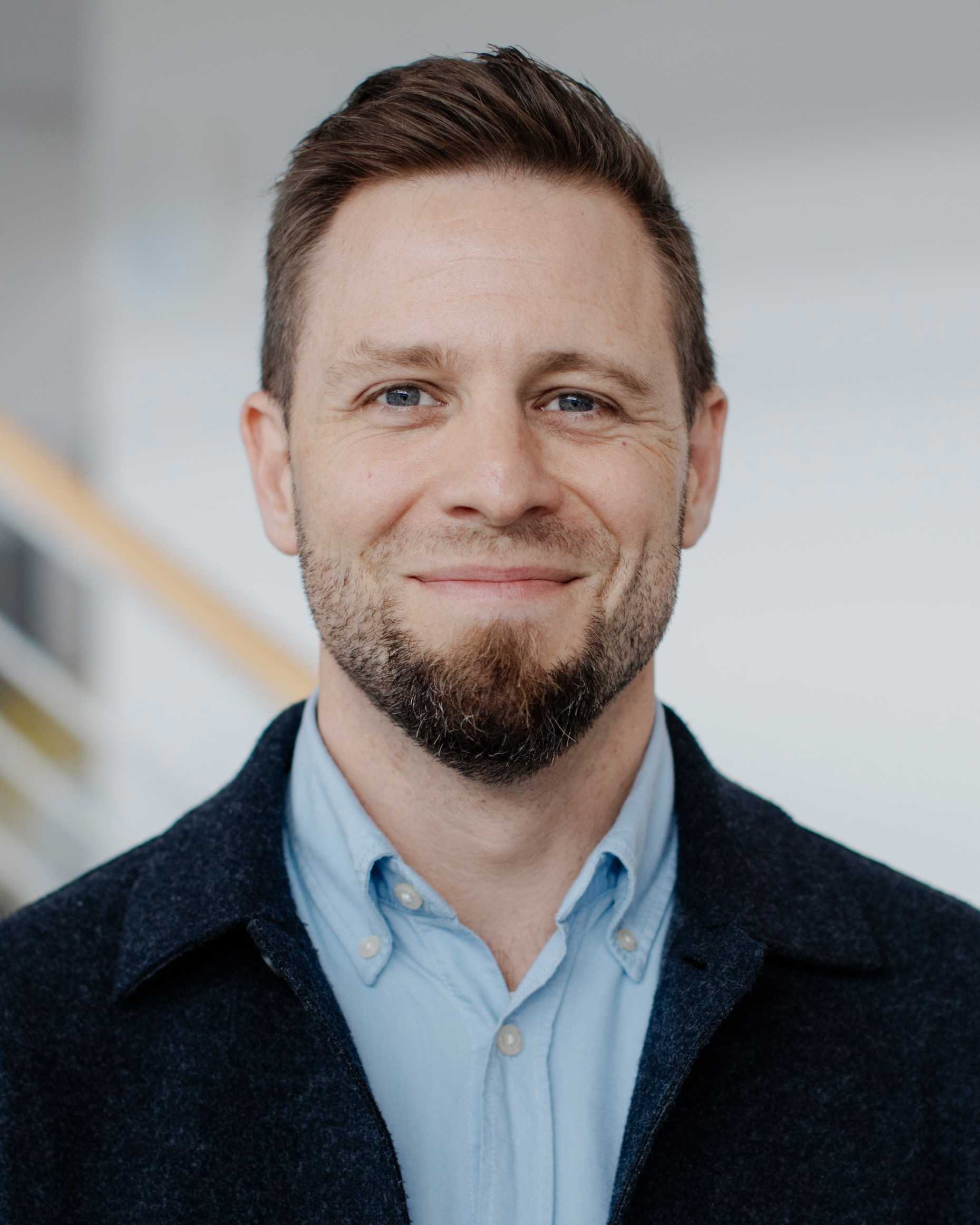}}]
{Sebastian P. Bayerl} received the B.Sc. degree in business informatics and the
M.Sc. degree in computer science from Rosenheim Technical University of Applied
Sciences, Rosenheim, Germany. He received the Ph.D. degree from
Friedrich-Alexander-Universit\"at Erlangen-N\"urnberg (FAU), Erlangen, Germany,
in 2024, with a dissertation on machine learning for stuttering detection and
classification in stuttering therapy. He is currently a Professor with the
Faculty of Computer Science, Rosenheim Technical University of Applied Sciences,
Rosenheim, Germany. His research interests include speech processing,
pathological speech processing, paralinguistics, and transferring audio
processing to industrial applications. Prof.\ Bayerl serves as a reviewer for
major international conferences in speech and language processing, including
INTERSPEECH, the IEEE International Conference on Acoustics, Speech and Signal
Processing (ICASSP), the IEEE Spoken Language Technology Workshop (SLT), the
IEEE Automatic Speech Recognition and Understanding Workshop (ASRU), and the
International Conference on Text, Speech, and Dialogue (TSD).

\end{IEEEbiography}

\EOD

\end{document}